%% file: main.tex
\documentclass[a4paper,UKenglish,cleveref,autoref,thm-restate]{lipics-v2021}

\usepackage{mathtools}
\usepackage{booktabs}
\usepackage{tabularx}
\usepackage{stmaryrd}

\nolinenumbers
\hideLIPIcs
\input{macros}

\title{Checking Fault Boundedness and Equivalence of Noisy Clifford ZX Diagrams Is \texorpdfstring{$\Pi_2^p$}{Pi\_2\^{}p}-Complete}
\titlerunning{Fault Boundedness and Equivalence Are $\Pi_2^p$-Complete}

\author{Jiachen Shen}{University of Houston, USA}{jshen28@cougarnet.uh.edu}{https://orcid.org/0000-0002-7233-497X}{}
\author{Hui Zhong\footnote{Corresponding author.}}{Miami University, USA}{zhongh7@miamioh.edu}{https://orcid.org/0009-0005-7952-007X}{}

\authorrunning{J. Shen and H. Zhong}
\Copyright{Jiachen Shen and Hui Zhong}



\begin{document}

\maketitle

\begin{abstract}
\input{sections/abstract}
\end{abstract}

\input{sections/intro}

\input{sections/prelim}
\input{sections/membership}
\input{sections/hardness}
\input{sections/around}
\input{sections/conclusion}
\input{sections/aiuse}

\bibliography{main}

\appendix
\input{appendix/app_membership}
\input{appendix/app_hardness}
\input{appendix/app_around}

\end{document}

%% file: macros.tex
\newcommand{\F}{\mathbb{F}_2}

\newcommand{\Z}{\mathbb{Z}}
\DeclareMathOperator{\wt}{wt}
\newcommand{\ket}[1]{\lvert #1\rangle}
\newcommand{\bra}[1]{\langle #1\rvert}
\newcommand{\one}{\mathbf{1}}
\newcommand{\gen}[1]{\langle #1\rangle}
\newcommand{\PiTwo}{\Pi_2^p}
\newcommand{\SigmaTwo}{\Sigma_2^p}
\newcommand{\fb}[1]{\mathrel{\widehat{\le}_{#1}}}
\newcommand{\fbu}{\mathrel{\widehat{\le}}}
\newcommand{\fe}[1]{\mathrel{\widehat{=}_{#1}}}
\newcommand{\feu}{\mathrel{\widehat{=}}}
\newcommand{\nfb}[1]{\mathrel{\widehat{\not\le}_{#1}}}
\newcommand{\eqs}{\doteq}
\newcommand{\neqs}{\mathrel{\not\doteq}}
\newcommand{\dH}{\delta_H}

%% file: sections/abstract.tex
Compilers for fault-tolerant quantum computers rewrite circuits, and a rewrite should not make any undetected failure cheaper, where the cost of a failure is the least total weight of the faults that cause it. Rüsch, Kissinger and Rodatz made this precise as four relations between ZX diagrams with weighted Pauli noise, namely fault boundedness and fault equivalence, each with a supplied threshold or for all thresholds. Against a diagram's own ideal version, one cheap undetectable fault that changes the diagram's map refutes these relations, and the known hardness results, which come from code distance, are of this kind. Against a noisy specification, the same fault may be answered by a fault of no greater weight with the same effect. We prove that all four relations are $\Pi_2^p$-complete for Clifford ZX diagrams. Our reduction from the covering radius of binary linear codes compares one diagram with itself under two noise models. The models differ in a single switch fault. A chain of parity checks leaves the specification the budget that covering radius allows. Consequently, unless $\mathrm{NP}=\mathrm{coNP}$, neither the yes-instances nor the no-instances of the reduction have certificates of polynomial size that can be checked in polynomial time. Under the same assumption, in any encoding checkable in polynomial time, no polynomial bounds the total encoded size of the shortest derivations that the rewrite rules of Rüsch, Kissinger and Rodatz, complete for nonzero Clifford diagrams, give for the yes-instances of the reduction.

%% file: sections/intro.tex
\section{Introduction}\label{sec:intro}

Quantum computers make errors all the time, so a compiler that rewrites a fault-tolerant circuit to save qubits and gates must check that every cheap failure of the new circuit is one that the old circuit can also show at no greater cost. To a logician, this is refinement under a cost order. Here a failure is an undetected change of the circuit's map, and its cost is the least total weight of the faults that cause it, as in an adversarial noise model~\cite{RPK25}. Fault-tolerant designs protect a computation by encoding it in an error-correcting code~\cite{Gottesman10}, and a rewrite must keep this protection~\cite{RPK25,RKR25}.

Rüsch, Kissinger and Rodatz made this condition precise as four relations between ZX diagrams with weighted Pauli noise, and for nonzero Clifford diagrams they gave complete rewrite rules for each relation~\cite[Thms.~6.2 and 6.5--6.7]{RKR25}. The known lower bounds for these relations come from code distance and compare a diagram with its ideal version, against which one cheap undetectable fault that changes the map is already a counterexample~\cite{RPK25}. A noise model lists the atomic faults that may occur, alone or together, and gives each a weight. A new diagram is \emph{$w$-fault-bounded} by a specification if every fault of weight below $w$ is detected or has a match. A match is a fault of the specification, of no greater weight, with the same effect. The empty fault counts too, so when the fault-free map of the new diagram is nonzero, the two fault-free maps must agree up to a nonzero scalar. Fault equivalence asks for both directions, and the versions without $w$ ask for every threshold. Rodatz, Poór and Kissinger state that checking fault equivalence is $\mathrm{NP}$-hard~\cite[Thm.~3.11]{RPK25}. Their proof shows that the distance of a code can be read off from the largest threshold at which a circuit is equivalent to its ideal version. So it reduces code distance to computing this threshold, a function, under Turing reductions. Their Proposition~3.7 and the construction in the proof of Theorem~3.11 also yield $\mathrm{coNP}$-hardness of the two relations with a supplied threshold, an inference we credit to them.

\begin{figure}[t]
\centering
\includegraphics[width=\linewidth]{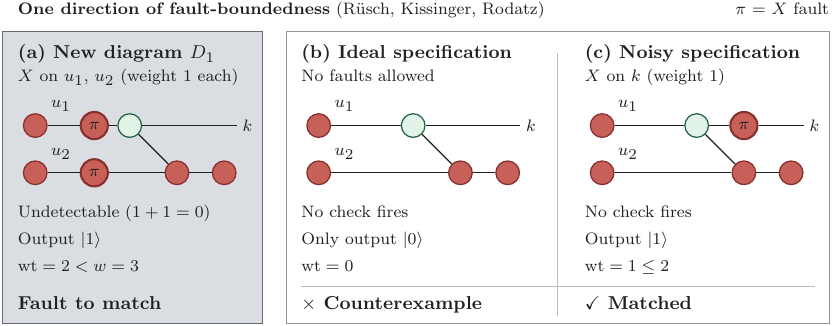}
\caption{One direction of fault boundedness on the running example, with threshold $w=3$. The undetectable fault in (a) changes the output, which refutes the ideal specification in (b). A fault of no greater weight in (c) produces the same output. For fault boundedness, every undetectable fault of weight below $3$ in (a) needs such a match.}
\label{fig:hero}
\end{figure}

Against a noisy specification, such a fault is no longer a counterexample by itself, because the specification may have a fault of no greater weight with the same effect. So fault boundedness, the relation that checks the new diagram against the specification, becomes a ``for every, there is'' question. For every cheap undetectable fault of the new diagram, there must be a fault of the specification of no greater weight with the same effect. \Cref{fig:hero} shows both situations on one small diagram, which prepares two bits on the wires $u_1$ and $u_2$ and outputs a copy of $u_1$ on the wire $k$.

Covering radius asks a question of the same shape, namely whether every syndrome is the sum of at most $r$ columns of a parity-check matrix $H$ of full row rank. Its direct translation into fault boundedness, however, rejects the yes-instance $H=I_2$, $r=2$, because in fault boundedness each fault sets the budget of its own match. In this instance, for example, a fault of weight one that produces the syndrome $11$ needs a match of weight at most one, while the specification needs two columns. Covering radius would give this syndrome the budget $r=2$, as it gives every syndrome the same budget $r$ (\cref{sec:naive}). Covering radius is $\PiTwo$-complete~\cite{McLoughlin84,GMR05}, so a reduction that repairs this difference gives the lower bound we need.

\subparagraph*{Overview of the approach.} Our reduction compares one diagram with itself under two noise models that differ in a single \emph{switch} fault. The diagram outputs a syndrome and one extra \emph{marker} bit, and a syndrome is marked when this bit is $1$. When $H$ has $m$ rows, the switch on the new side gives every marked syndrome a fault of the same weight $m+1$. In contrast, the specification must pay $m+1-r$ of this weight for the marker. This leaves $r$ for the syndrome. For every $y$, the switch together with one of the two selector faults for each row produces the marked syndrome $(1,y)$ at weight exactly $m+1$. The choice of selector in each row sets that row's bit of $y$ (\cref{lem:realize,lem:weights}). On the specification side the switch is missing, and the marker can only be flipped through a \emph{chain of parity checks} that forces $L=m+1-r$ faults at once. The cheapest fault of the specification that produces $(1,y)$ then costs $L+\dH(y)$, where $\dH(y)$ is the fewest columns that add up to $y$. Since $L+r=m+1$, the switched fault is matched exactly when $\dH(y)\le r$, so the check passes exactly when the covering radius is at most $r$ (\cref{thm:hard}). Both noise models produce the same effects, and their cheapest weights differ exactly on the marked syndromes with $\dH(y)>r$ (\cref{lem:cost,cor:costA}). The systematic form of the parity-check matrix prevents mixed faults from buying a cheaper match (\cref{lem:cost}).

\subparagraph*{Our results.} We prove that all four relations are $\PiTwo$-complete (\cref{thm:mem,thm:hard}), already for one diagram compared with itself under two noise models that differ in one atomic fault. So, unless $\mathrm{NP}=\mathrm{coNP}$, no polynomial-time verifier can accept a certificate of polynomial size for each yes-instance of our reduction and reject every certificate on every no-instance. The same holds with yes and no exchanged (\cref{cor:der}). Membership holds for every input that the definitions allow, with weights and thresholds in binary. It rests on two facts. We can quantify over sets of atomic faults, which avoids computing minimum weights, and we can compare Clifford diagrams in polynomial time. Hardness on such pairs holds even when all atomic faults are single-wire bit flips of unit weight and all spiders are phase-free with degree one or three. For the two relations with a threshold, hardness holds under these restrictions with the threshold set to one more than the number of outputs.

\subparagraph*{Contributions.}
\begin{itemize}
\item \emph{Exact classification.} We place all four relations exactly at $\PiTwo$, including the two without a threshold, beyond the earlier lower bounds of \cref{tab:known} (\cref{thm:mem,thm:hard}).
\item \emph{Hardness on one diagram.} We reduce covering radius to comparing one diagram with itself. Unlike the earlier reductions against an ideal version, ours leaves the specification $r$ columns to match each marked syndrome, through one switch fault and a chain of parity checks (\cref{sec:hardness}).
\item \emph{Proof size for the complete rules.} We prove that, unless $\mathrm{NP}=\mathrm{coNP}$, in any encoding checkable in polynomial time, no polynomial bounds the encoded size of the shortest derivations in the complete rewrite rules for the yes-instances of our reduction. This turns the classification into a limit on proof size (\cref{sec:around}).
\item \emph{Around the classification.} We show that, unless $\mathrm{coNP}=\PiTwo$, the second quantifier comes from the faults of the specification. Against the same diagram without faults, the relations are $\mathrm{coNP}$-complete with a threshold and polynomial without one (\cref{sec:around}).
\end{itemize}

\begin{table}[t]
\centering
\small
\caption{Known results and ours. ``Ideal'' means that the specification is the same diagram with no faults. The second row is an inference from \cite[Prop.~3.7 and the proof of Thm.~3.11]{RPK25} and \cite{KK23,GJS25}.}
\label{tab:known}
\begin{tabularx}{\linewidth}{@{}Xllll@{}}
\toprule
Problem & Specification & Result & Reduction & Source\\
\midrule
largest threshold of fault equivalence & ideal & $\mathrm{NP}$-hard & Turing & \cite{RPK25}\\
fault-bounded or -equivalent, $w$ given & ideal & $\mathrm{coNP}$-hard & many-one & \cite{RPK25,KK23,GJS25,RKR25}\\
all four relations, nonzero diagrams & noisy & complete rules & --- & \cite{RKR25}\\
covering radius & --- & $\PiTwo$-complete & many-one & \cite{McLoughlin84,GMR05}\\
minimum distance; coset weight & --- & $\mathrm{NP}$-complete & many-one & \cite{Vardy97,BMvT78}\\
\midrule
all four relations & noisy & $\PiTwo$-complete & many-one & \cref{cor:complete}\\
fault-bounded or -equivalent, $w$ given & ideal & $\mathrm{coNP}$-complete & many-one & \cref{cor:ideal}\\
largest passing threshold & noisy & $\PiTwo$-hard, in $\mathrm{FP}^{\SigmaTwo}$ & Turing & \cref{prop:thr}\\
fault-bounded or -equivalent, no $w$ & ideal & in $\mathrm{P}$ & --- & \cref{cor:idealP}\\
fault-bounded, both in the linear fragment, no checks on the new side & noisy & $\mathrm{NP}$-complete & many-one & \cref{prop:linear}\\
fault-bounded or -equivalent, fixed $w$ & noisy & in $\mathrm{P}$ & --- & \cref{rem:par}\\
cheap logical fault; cheap effect & --- & $\mathrm{NP}$-complete & many-one & \cref{prop:sub}\\
\bottomrule
\end{tabularx}
\end{table}

\subparagraph*{Organisation.} \Cref{sec:prelim} defines the model and the four relations. \Cref{sec:membership} proves membership, \cref{sec:hardness} proves hardness, and \cref{sec:around} collects the results around the classification, including the consequence for proof size. \Cref{sec:conclusion} concludes. \Cref{sec:hardness} proves the reduction correct, and \cref{app:membership,app:hardness,app:around} give the remaining proofs and the construction details.

\subparagraph*{Related work.} In earlier work, Rodatz, Poór and Kissinger gave a sufficient condition for distance-preserving ZX rewrites, which matches every undetectable error of either side with an error of no greater weight on the other~\cite[Prop.~3.2]{RPK24}. They then introduced fault equivalence for circuits with adversarial noise and showed that the distance of a circuit is the largest threshold at which it is fault-equivalent to its ideal version~\cite[Prop.~3.7]{RPK25}. In the proof of their Theorem~3.11, the circuit measures the stabilizers of a code perfectly, lets faults act and measures them perfectly again, and its distance is the distance of the code. With a threshold $t+1$, this circuit passes exactly when the distance exceeds $t$. Deciding whether a Calderbank--Shor--Steane (CSS) code has distance at most $t$ is $\mathrm{NP}$-hard~\cite{KK23,GJS25}. So the relations with a threshold are $\mathrm{coNP}$-hard under many-one reductions. We read this off their results and credit it to them. For fault boundedness, the inference also uses that a diagram without faults is always fault-bounded by a diagram with the same map~\cite[Prop.~2.15]{RKR25}. Rüsch, Kissinger and Rodatz extended the relations to ZX diagrams with weighted noise and a direction. They proved that their rewrite rules are complete for nonzero Clifford diagrams. They also derived a checker whose running time is exponential in the number of qubits and detecting regions, whereas a naive checker's running time is exponential in the number of faults~\cite{RKR25,Ruesch25}.

Other tools verify the fault tolerance of a given implementation by symbolic execution~\cite{CLF25}, or search for smaller circuits through rewrites that each preserve fault equivalence~\cite{JLK26}. Our results classify the decision problem itself, for arbitrary pairs of Clifford ZX diagrams with weighted Pauli noise.

Our reductions start from coding theory, where covering radius is $\PiTwo$-complete~\cite{McLoughlin84,GMR05}, while minimum distance~\cite{Vardy97} and coset weight~\cite{BMvT78} are $\mathrm{NP}$-complete.

For the upper bound, we use that Clifford diagrams can be simulated and compared efficiently~\cite{AG04,Backens14,KvdW24}. Complete equational theories for quantum circuits are an active topic in logic~\cite{Clement26}, and our proof-size result concerns such a complete calculus for noisy diagrams.

%% file: sections/prelim.tex
\section{Preliminaries}\label{sec:prelim}

Our model is that of Rüsch, Kissinger and Rodatz~\cite{RKR25}: Clifford ZX diagrams, faults on their wires, and four relations that compare two noisy diagrams. We follow their definitions exactly. The small diagram of \cref{fig:hero} is our running example.

Throughout, $\F$ is the field with two elements, $|x|$ is the Hamming weight of a vector $x\in\F^n$, $\one_m\in\F^m$ is the all-ones vector, and vectors are column vectors.

\subsection{Clifford ZX diagrams}

A ZX diagram is a network of small tensors, called spiders, joined by wires. It describes a linear map between qubits~\cite{CD11,KvdW24}. A wire carries a qubit, with the computational basis $\ket0,\ket1$ and the second basis $\ket{\pm}=(\ket0\pm\ket1)/\sqrt2$, and $\ket{b,c}$ stands for $\ket b\otimes\ket c$. A Z-spider with $p$ inputs, $q$ outputs and phase $\alpha$ is the map $\ket{0}^{\otimes q}\bra{0}^{\otimes p}+e^{i\alpha}\ket{1}^{\otimes q}\bra{1}^{\otimes p}$, and an X-spider is the same map written in the basis $\ket{+},\ket{-}$. A diagram is \emph{Clifford} when every phase is a multiple of $\pi/2$. Diagrams may also contain Hadamard boxes, identities, swaps, cups and caps, and they compose by plugging wires together. A diagram without inputs describes a state, and one without any boundary wire describes a scalar. A spider with inputs but no outputs keeps only part of its input, so a diagram may describe a post-selected map that is not unitary and may even be zero.

Following~\cite{RKR25}, we compare maps up to a nonzero scalar. We write $D\eqs D'$ when $D=\lambda D'$ for some complex $\lambda\neq 0$, and we also regard any two zero maps of the same type as equal.

Four phase-free spiders do all the work in our constructions. Let $X_{p,q}$ and $Z_{p,q}$ denote spiders of phase $0$ with $p$ inputs and $q$ outputs. For bits $b,c\in\F$, a direct calculation from the definition gives
\begin{center}
\begin{tabular}{@{}llll@{}}
\toprule
preparation & copy & XOR & zero test\\
\midrule
$X_{0,1}=\sqrt2\,\ket{0}$ & $Z_{1,2}\ket{b}=\ket{b,b}$ & $X_{2,1}\ket{b,c}=\tfrac{1}{\sqrt2}\ket{b\oplus c}$ & $X_{1,0}\ket{b}=\sqrt2\cdot[b=0]$\\
\bottomrule
\end{tabular}
\end{center}
Together they let a diagram copy bits, add them over $\F$, and check that a sum is zero. A check that sees a $1$ multiplies the whole map by zero, which is how a diagram detects an error.

\subsection{Faults and noise models}

A fault is a Pauli error on some of the wires. On a bit, $X\ket b=\ket{b\oplus1}$ flips it, $Z\ket b=(-1)^b\ket b$ changes the sign of $\ket1$, and $Y$ is $XZ$ up to a global phase. Formally, for a diagram $D$ with edge set $E$, a fault $F$ puts one of $I,X,Y,Z$ on every edge, and global phases are ignored. So the faults on $D$ form a group isomorphic to $\F^{2|E|}$, in which a product of faults is the sum of their bit vectors. The faulty diagram $D^F$ applies these Paulis to their edges. An $X$ on an edge is an X-spider of phase $\pi$ inserted into the wire, and a $Z$ is a Z-spider of phase $\pi$. A fault $F$ is \emph{detectable} if $D^F=0$ and \emph{undetectable} otherwise~\cite[Def.~2.6]{RKR25}.

A noise model says which faults may happen and how much each costs. A \emph{noise model} $N$ on $D$ is a finite set of faults, called \emph{atomic faults}, with a positive integer weight $N(A)$ for each atomic fault $A$. Every product of atomic faults may happen, so the possible faults form the generated group $\gen{N}$. The weight of a possible fault is the cost of the cheapest way to produce it~\cite[Def.~2.8]{RKR25}:
\[
\wt_N(F)=\min\Bigl\{\textstyle\sum_{A\in S}N(A)\;:\;S\subseteq N,\ \prod_{A\in S}A=F\Bigr\}.
\]
In particular the identity fault $I$ has weight $0$ through the empty set, and every other fault has weight at least $1$. An atomic fault may act on several edges at once. In our main hardness construction, however, every atomic fault is an $X$ on a single edge and has weight~$1$.

\begin{example}\label{ex:running}
In the running example, an undetectable fault of weight $2$ changes the map, and \cref{fig:hero} uses it to compare the two kinds of specification. The diagram of \cref{fig:hero}(a) prepares two bits $u_1$ and $u_2$. It copies $u_1$ to the output wire $k$ and to an XOR with $u_2$, and it tests that this XOR is zero. Without faults, both bits are $0$ and the map is $2\ket{0}$, since the four scalar factors multiply to $\sqrt2\cdot\sqrt2\cdot\tfrac{1}{\sqrt2}\cdot\sqrt2=2$. An $X$ on the wire of $u_1$ alone makes the check see $1+0=1$, so the map becomes zero and the fault is detectable. The same holds for $u_2$ alone. An $X$ on both wires makes the check see $1+1=0$. This fault is undetectable, and it flips the output to $2\ket{1}$. If the noise model consists of exactly these two single-wire faults, each of weight $1$, this undetectable fault has weight~$2$.
\end{example}

\subsection{The four relations}

Rüsch, Kissinger and Rodatz compare a new diagram $D_1$ with a specification $D_2$. The new diagram may replace the specification if every cheap fault of $D_1$ is either detected or behaves like a fault of $D_2$ that is no heavier.

\begin{definition}[{\cite[Defs.~2.10 and 2.11]{RKR25}}]\label{def:relations}
Let $D_1,D_2$ be Clifford ZX diagrams of the same type with noise models $N_1,N_2$, and let $w$ be a positive integer. We write $D_1\fb{w}D_2$ to say that $D_1$ under $N_1$ is \emph{$w$-fault-bounded} by $D_2$ under $N_2$. This holds if every fault $F_1\in\gen{N_1}$ with $\wt_{N_1}(F_1)<w$ is detectable or has a fault $F_2\in\gen{N_2}$ with
\[
\wt_{N_2}(F_2)\le\wt_{N_1}(F_1)\quad\text{and}\quad D_2^{F_2}\eqs D_1^{F_1}.
\]
It is \emph{fault-bounded}, written $D_1\fbu D_2$, if $D_1\fb{w}D_2$ for every positive integer $w$. The diagrams are \emph{$w$-fault-equivalent}, written $D_1\fe{w}D_2$, if $D_1\fb{w}D_2$ and $D_2\fb{w}D_1$, and \emph{fault-equivalent}, written $D_1\feu D_2$, if this holds for every $w$.
\end{definition}

We write the noise models only when they are not clear from the context. Three details of the definition matter later. The threshold is strict, the matching fault may have equal weight, and maps are compared up to a nonzero scalar. The fault-free behaviour is also part of the definition. The identity fault has weight $0<w$, and it is the only fault of weight $0$, so when $D_1\neq0$ the relation $D_1\fb{w}D_2$ forces $D_2\eqs D_1$.

As written, the relations compare which maps faults can produce and at what weight. Rodatz, Poór and Kissinger introduced such adversarial noise models with unit weights~\cite[Def.~2.3]{RPK25}, and Rüsch, Kissinger and Rodatz allowed any positive integer weights~\cite[Defs.~2.7 and 2.8]{RKR25}. The weight is the price of a fault, and the relations ask about the cheapest way to cause each effect. The next lemma makes this precise. For $i\in\{1,2\}$ and a nonzero map $M$ of the right type, let the \emph{effect cost}
\[
c_i(M)=\min\{\wt_{N_i}(F)\;:\;F\in\gen{N_i},\ D_i^F\eqs M\}
\]
be the weight of the cheapest fault of $D_i$ that produces $M$, with $c_i(M)=+\infty$ if no fault does.

\begin{lemma}\label{lem:effectcost}
$D_1\fb{w}D_2$ holds if and only if every nonzero map $M$ with $c_1(M)<w$ has $c_2(M)\le c_1(M)$.
\end{lemma}

\begin{proof}
Fix a nonzero $M$ with $c_1(M)<w$. Every fault $F_1$ of $D_1$ that produces $M$ has weight at least $c_1(M)$, and since the faults producing $M$ form a nonempty finite set, a fault of weight exactly $c_1(M)$ produces $M$. So all faults producing $M$ below the threshold have a match of no greater weight exactly when the cheapest one has, that is, when $c_2(M)\le c_1(M)$. Every undetectable fault $F_1$ below the threshold produces such an $M$, since $c_1(M)\le\wt_{N_1}(F_1)<w$. Detectable faults produce the zero map and need no match.
\end{proof}

Rüsch states fault boundedness of one diagram under two noise models in this form, with effect weights~\cite[Def.~3.11 and Prop.~3.12]{Ruesch25}. Seen this way, $w$-fault boundedness compares two cost functions on the same set of maps, pointwise below the threshold. Our hardness reduction builds two cost functions on one diagram whose noise models differ in a single atomic fault.

On the running example, the same fault refutes the comparison with the ideal specification and has a match under the noisy one, as \cref{fig:hero} shows for threshold $w=3$. In panel~(b) the specification is the same diagram with no faults allowed, so the only map it can produce is $\ket{0}$, up to a scalar. The undetectable fault of panel~(a) has weight $2<3$ and produces $\ket{1}$, so the new diagram is not $3$-fault-bounded by the ideal specification. In panel~(c) the specification may suffer an $X$ on its output wire, with weight $1$. This fault produces $\ket{1}$ at weight $1\le2$ and matches the fault of panel~(a). The single-wire faults of panel~(a) are detectable and the identity matches the identity, so the new diagram is $3$-fault-bounded by the noisy specification. The two are still not $3$-fault-equivalent, because the weight-one fault of panel~(c) has no match of weight at most one in panel~(a).

\subsection{Decision problems and coding background}

An instance lists each diagram explicitly, with its spiders and their phases, its other generators, its wires and its ordered boundary. Each atomic fault is given as a bit vector with two bits per edge, and weights and thresholds are written in binary. We study four decision problems. The input of \emph{$w$-fault-boundedness} is $(D_1,N_1,D_2,N_2,w)$, and the question is whether $D_1\fb{w}D_2$. The problem \emph{$w$-fault-equivalence} has the same input and asks whether $D_1\fe{w}D_2$. The inputs of \emph{fault-boundedness} and \emph{fault-equivalence} have no threshold, and they ask whether $D_1\fbu D_2$ and whether $D_1\feu D_2$. We call the first two the \emph{thresholded} relations.

Write $|x|$ for the length of the input $x$. A language $A$ is in $\PiTwo$ if there are polynomials $p,q$ and a polynomial-time predicate $R$ with the following property~\cite{Stockmeyer76}. For each input $x$, we have $x\in A$ if and only if every $u\in\{0,1\}^{p(|x|)}$ has some $v\in\{0,1\}^{q(|x|)}$ with $R(x,u,v)$. The class $\SigmaTwo$ consists of the complements. Hardness is always under polynomial-time many-one reductions unless we say otherwise.

Our lower bound comes from covering radius, a coding problem that asks whether every syndrome can be reached with few columns of a parity-check matrix. Let $H\in\F^{m\times n}$ be a binary matrix. For a syndrome $y\in\F^m$, the \emph{minimum coset weight}
\[
\dH(y)=\min\{|x|\;:\;x\in\F^n,\ Hx=y\}
\]
is the fewest columns of $H$ that add up to $y$, with $\min\emptyset=+\infty$ when no columns do. A parity-check matrix $H$ of full row rank reaches every syndrome, and its \emph{covering radius} is $\rho(H)=\max_{y\in\F^m}\dH(y)$. For example, $H=[1]$ has $\dH(0)=0$, $\dH(1)=1$ and $\rho(H)=1$, and $H=I_2$ has $\rho(H)=2$, attained at $y=11$. The \emph{covering radius problem} asks, given a full-row-rank $H$ and an integer $r$, whether $\rho(H)\le r$, that is, whether every syndrome $y$ has some $x$ with $Hx=y$ and $|x|\le r$. This question has the same ``for every, there is'' shape as fault boundedness. The problem is in $\PiTwo$ by this shape. McLoughlin proved that it is $\PiTwo$-hard~\cite{McLoughlin84}, and Guruswami, Micciancio and Regev proved it $\PiTwo$-hard for full-row-rank parity-check matrices under many-one reductions, even in a gap version~\cite[Thm.~5.5]{GMR05}.

%% file: sections/membership.tex
\section{Membership in $\PiTwo$}\label{sec:membership}

In this section, we show that all four relations can be decided with one ``for every'' and one ``there is'' quantifier over polynomial-size strings. Two obstacles stand in the way. The weight of a fault is a minimum over exponentially many sets of atomic faults, and comparing two faulty diagrams means comparing maps of exponential dimension. We remove the first obstacle by quantifying over sets of atomic faults, which carry their cost on their face, and the second by a polynomial-time test for Clifford diagrams.

\begin{theorem}\label{thm:mem}
Each of the four problems $w$-fault-boundedness, $w$-fault-equivalence, fault-boundedness and fault-equivalence is in $\PiTwo$. This holds for every input allowed by \cref{def:relations}. The Clifford ZX diagrams can contain Hadamard boxes, cups and caps. They can also contain post-selection and scalar parts, and their map can be zero. In the noise models, an atomic fault can act on several edges. The input gives weights and thresholds in binary.
\end{theorem}

\subsection{Comparing Clifford diagrams in polynomial time}

The proof tests faulty Clifford diagrams for zero and for equality up to a scalar, and Clifford diagrams are known to be easy to evaluate. Stabilizer circuits can be simulated efficiently~\cite{AG04}, the ZX-calculus is complete for them~\cite{Backens14}, and Clifford diagrams have normal forms that make ``virtually everything we would want to do with such a diagram'' efficient~\cite[p.~166 and Sect.~5.5]{KvdW24}. Our relations require two tests on open diagrams that may contain post-selection. One test checks whether a map is zero. The other checks whether two maps are equal up to a nonzero scalar, even when one or both maps are zero. The following lemma states them with a short self-contained proof.

\begin{restatable}[semantics lemma]{lemma}{semanticslemma}\label{lem:semantics}
Given two Clifford ZX diagrams $A$ and $B$ of the same type, with arbitrary Pauli faults inserted on their edges, one can decide in deterministic polynomial time whether $A=0$ and whether $A\eqs B$.
\end{restatable}

The proof, in \cref{app:semantics}, turns every closed diagram into a quadratic exponential sum whose size can be computed exactly. A diagram without boundary is a sum over the Boolean values of its wires. With one extra variable per spider and per equality constraint, its value takes the form $2^{-h/2}\sum_{x\in\F^n}i^{q(x)}$, where $q$ is a quadratic form with coefficients modulo $4$. The squared magnitude of the sum $\sum_x i^{q(x)}$ is either $0$ or exactly $2^{n+d}$, where $d$ is the dimension of the kernel of a binary matrix read off from $q$, and Gaussian elimination tells which case holds. So the squared magnitude of the value is $0$ or $2^{n+d-h}$. To handle a diagram $A$ with boundary, we join a mirror image of $A$, with all phases negated, to $A$ along every boundary wire. This closed diagram $C_{AA}$ has value $\langle a,a\rangle=\|a\|^2$, where $a$ lists the matrix entries of $A$, so $A=0$ exactly when $|C_{AA}|^2=0$. For equality we compute $U=|C_{AA}|^2$, $V=|C_{BB}|^2$ and $W=|C_{AB}|^2$, which are all $0$ or powers of two. The zero cases come first. If $U=V=0$, both maps are zero and hence equal. If exactly one of $U,V$ is zero, the maps differ. Otherwise both maps are nonzero, and by the equality case of the Cauchy--Schwarz inequality $A\eqs B$ holds exactly when $W^2=UV$. The order matters, because $W^2=UV$ also holds when exactly one map is zero. All exponents are signed integers of size $O(M)$ for a diagram of size $M$, so every comparison is an exact comparison of integer exponents.

\subsection{Quantifying over sets of atomic faults}

With this equality test, a proposed match can be checked in polynomial time, and it remains to say what the two quantifiers range over. They range over sets of atomic faults, whose costs can be read off directly, and a set that is not the cheapest for its fault does no harm. Let $N_i$ have atomic faults $A_{i,1},\dots,A_{i,m_i}$ with weights $c_{i,1},\dots,c_{i,m_i}$. A bit vector $s\in\{0,1\}^{m_i}$ selects a set of atomic faults, which produces the fault and has the cost
\[
P_i(s)=\prod_{j\,:\,s_j=1}A_{i,j}\qquad\text{and}\qquad C_i(s)=\sum_{j=1}^{m_i}s_jc_{i,j}.
\]
Faults commute and square to the identity, so every possible fault is $P_i(s)$ for some $s$, and its weight is the least cost of such an $s$. Computing that least cost is itself an optimisation problem. The next lemma states fault boundedness through sets of atomic faults, so this optimisation is never needed.

\begin{lemma}\label{lem:subsets}
For sets $s$ of atomic faults of $N_1$ and $t$ of $N_2$, given as bit vectors, let $R_{12,w}(s,t)$ be the predicate
\[
C_1(s)\ge w\quad\lor\quad D_1^{P_1(s)}=0\quad\lor\quad\bigl(C_2(t)\le C_1(s)\ \land\ D_1^{P_1(s)}\eqs D_2^{P_2(t)}\bigr).
\]
Then $D_1\fb{w}D_2$ holds if and only if for every $s\in\{0,1\}^{m_1}$ there is $t\in\{0,1\}^{m_2}$ with $R_{12,w}(s,t)$.
\end{lemma}

\begin{proof}
Suppose $D_1\fb{w}D_2$, and fix $s$ with $C_1(s)<w$ and $D_1^{P_1(s)}\neq0$. The fault $F=P_1(s)$ has weight at most $C_1(s)<w$, so it has a match $G$ with $\wt_{N_2}(G)\le\wt_{N_1}(F)$. A cheapest set $t$ producing $G$ has $C_2(t)=\wt_{N_2}(G)\le C_1(s)$, so $R_{12,w}(s,t)$ holds. Conversely, fix a fault $F$ of $D_1$ with $\wt_{N_1}(F)<w$, and take a cheapest set $s$ producing it, so $C_1(s)=\wt_{N_1}(F)$. Some $t$ satisfies $R_{12,w}(s,t)$. If $F$ is undetectable, the third disjunct holds, and $G=P_2(t)$ has $\wt_{N_2}(G)\le C_2(t)\le C_1(s)=\wt_{N_1}(F)$ and $D_2^G\eqs D_1^F$.
\end{proof}

Sets that are not the cheapest cause no trouble, because the universal quantifier also visits a cheapest set. A set $s$ for $F$ that is not the cheapest may grant the matching fault a larger budget than the definition allows. But the visit to a cheapest set for $F$ enforces the exact budget. On the other side, any set $t$ within the budget certifies that its fault is cheap enough. For example, let $N_1$ have the atoms $X_e$ and $X_f$ of weight $1$ and $X_eX_f$ of weight $5$. The fault $X_eX_f$ has weight $2$. Take $w>5$ and suppose that $X_eX_f$ is undetectable in $D_1$. The set of the third atom then grants a budget of $5$, but the set of the first two atoms is also visited and demands a match of weight at most $2$.

The two directions of fault equivalence combine into one predicate: $D_1\fe{w}D_2$ holds if and only if for every $(s_1,s_2)$ there is $(t_2,t_1)$ with $R_{12,w}(s_1,t_2)$ and $R_{21,w}(s_2,t_1)$, where $R_{21,w}$ exchanges the roles of the diagrams.

For the relations without threshold, one threshold suffices, namely one above the total weight of either noise model. Let $T_i=\sum_jc_{i,j}$ be the total weight of $N_i$. Every fault of $D_i$ has weight at most $T_i$, so with $W=1+\max\{T_1,T_2\}$,
\[
D_1\fbu D_2\iff D_1\fb{W}D_2\qquad\text{and}\qquad D_1\feu D_2\iff D_1\fe{W}D_2 .
\]
The number $W$ may be exponentially large, but it has polynomially many bits.

\begin{proof}[Proof of \cref{thm:mem}]
The vectors $s$ and $t$ have at most as many bits as the input. Evaluating $R_{12,w}(s,t)$ takes polynomial time, because the products $P_i(s)$ are sums of bit vectors, the costs are sums of binary numbers, and the zero and equality tests are those of \cref{lem:semantics}. So \cref{lem:subsets} and the combined predicate put the two thresholded relations in $\PiTwo$, and the threshold $W$ reduces the other two to them. The detailed size bounds are in \cref{app:membership}.
\end{proof}

%% file: sections/hardness.tex
\section{Hardness on one diagram}\label{sec:hardness}

In this section, we reduce the covering radius problem to all four relations at once. The reduction builds one diagram and gives it two noise models that differ in a single atomic fault, called the switch. We first state the result and explain why the direct translation of covering radius fails. We then build the diagram and prove the reduction correct in three steps. The realization lemma gives the map of every set of faults, and the weight lemma gives its weight. Together the two lemmas give the exact cost of every effect under both noise models, so the yes and no cases follow.

\begin{theorem}\label{thm:hard}
There is a polynomial-time map from instances $(H,r)$ of the covering radius problem to triples $(D,N_A,N_B)$ and thresholds $w$ such that, for $A=(D,N_A)$ and $B=(D,N_B)$, the following are equivalent: $\rho(H)\le r$; $A\fb{w}B$; $A\fe{w}B$; $A\fbu B$; $A\feu B$. Consequently all four problems are $\PiTwo$-hard even when the instances have all the following properties.
\begin{itemize}
\item the two diagrams are the same state diagram, whose fault-free map is a nonzero multiple of $\ket{0}^{\otimes(m+1)}$, where $m$ is the number of rows of $H$ after the normalisation below;
\item $N_A$ contains $N_B$ and exactly one more atomic fault;
\item every atomic fault is an $X$ on its own internal edge and has weight $1$, no other edge carries a fault, and each check post-selects a parity on $0$;
\item every spider has phase $0$ and degree $1$ or $3$, and there are no Hadamard boxes;
\item for the thresholded relations, $w=m+2$, one more than the number of outputs.
\end{itemize}
The same holds when every atomic fault is a $Y$, and when every atomic fault is a $Z$ and the fault-free map is a nonzero multiple of $\ket{+}^{\otimes(m+1)}$.
\end{theorem}

One reduction serves all four problems, and on its instances the four relations coincide, because the reverse direction always holds and a pass at threshold $m+2$ already gives the relation without threshold. With \cref{thm:mem}, all four problems are therefore $\PiTwo$-complete.

\begin{corollary}\label{cor:complete}
For Clifford ZX diagrams with weighted Pauli noise, each of the four problems $w$-fault-boundedness, $w$-fault-equivalence, fault-boundedness and fault-equivalence is $\PiTwo$-complete.
\end{corollary}

\subsection{Why the direct translation fails}\label{sec:naive}

The obvious translation of covering radius gives the new diagram one cheap fault for each nonzero syndrome, which already takes $2^m-1$ atomic faults, and it also gives wrong answers. It lets the specification produce $y$ with column faults of $H$, so that its cheapest match costs $\dH(y)$, and sets the threshold to $r+1$. Take $H=I_2$ and $r=2$, a yes-instance since $\rho(I_2)=2$, and give the new diagram only the three atomic faults $10$, $01$ and $11$ of weight one. The fault for $11$ needs a match of weight at most one, but the specification needs two columns. The reason is that fault boundedness compares each match with the weight of the fault it matches, while covering radius gives every syndrome the same budget $r$. If instead both sides charge the same costs, every fault matches itself and every instance is accepted.

With our fix, every marked syndrome has a switched fault of the same weight on the new side. The specification has a match of no greater weight for that fault exactly when the syndrome needs at most $r$ columns. Our construction gets the first from the switch. For every syndrome, the switch and one selector fault from each pair below have total weight $m+1$. We get the second from a chain of parity checks that makes every match of a marked syndrome pay the fixed cost $L=m+1-r$ for the marker. The coding-theory side of this comparison, covering radius, is classical. Graham and Sloane already split the fewest columns that add up to a syndrome by whether one chosen column is used~\cite[Thm.~2]{GS85}. What is new, however, is a way to realize the comparison of two such cost functions on one phase-free diagram with spiders of degree one or three, where the noise models differ in one atomic fault.

\subsection{Normalising the covering-radius instance}

The construction needs $H$ in the systematic form $[I_m\mid P]$, which later keeps mixed faults from buying a cheaper match (\cref{ex:systematic}), and this form costs nothing. Let $H\in\F^{m\times n}$ have full row rank and let $r$ be an integer. If $m=0$, $r<0$ or $r\ge m$, the answer is immediate, and we output a fixed instance: $H=[1]$ with $r=1$ for a yes-instance and $r=0$ for a no-instance. Otherwise Gaussian elimination and a column permutation bring $H$ into the systematic form $H=[I_m\mid P]$ without changing its covering radius. The row operations replace each syndrome $y$ by $Gy$ for an invertible $G$ and preserve its cost under this relabelling. Column permutations also preserve every $\dH(y)$. The systematic form matters. For an invertible $3\times3$ matrix $H$ with $H\cdot111=100$, the syndrome $100$ needs three columns, while the two selector faults $a=b=100$ produce the unmarked effect $(0,100)$ at weight two. We also delete zero columns and repeated columns other than the systematic ones. This does not change any $\dH(y)$, because a cheapest way to reach $y$ never uses a zero column or the same column twice. From now on $H=[I_m\mid P]$, $1\le m$, $0\le r\le m$, and we set
\[
L=m+1-r\qquad\text{and}\qquad w=m+2,
\]
so that $1\le L\le m+1$ and $L+r=m+1$.

\subsection{The construction}

All diagrams of our reductions come from one linear fragment, given by two matrices over $\F$, one for the checks and one for the outputs.

\begin{restatable}[linear realization]{lemma}{linearlemma}\label{lem:linear}
Given $E\in\F^{p\times v}$, $O\in\F^{q\times v}$ and positive integer weights $c_1,\dots,c_v$, one can build in polynomial time a state diagram $D$ with $v$ atomic faults, the $j$-th being an $X$ of weight $c_j$ on its own internal edge, such that every $u\in\F^v$ selects a fault $F_u$ with
\[
D^{F_u}=\begin{cases}\lambda\ket{Ou}&\text{if }Eu=0,\\0&\text{otherwise,}\end{cases}\qquad\wt(F_u)=\textstyle\sum_jc_ju_j,
\]
where $\lambda\ne0$ does not depend on $u$. All spiders have phase $0$ and degree $1$ or $3$, and the fault-free map is $\lambda\ket{0^q}$.
\end{restatable}

The proof is in \cref{app:sub}. In this fragment the effect $\lambda\ket y$ costs $\min\{\sum_jc_ju_j: Eu=0,\ Ou=y\}$, with $\min\emptyset=+\infty$. For example, with one variable of weight $c_1$, no checks and $O=[1]$, the diagram prepares $\lambda\ket0$, and the fault on the variable turns it into $\lambda\ket1$ at weight $c_1$. Our reduction compares two such cost functions pointwise, with one additional generator on the new side. Covering radius is the coding side of this comparison, and the switch, the selectors and the chain are the new part. Our diagram is the case of \cref{lem:linear} with unit weights, $v=n+2m+L+1$ variables, the $m+L-1$ checks \eqref{eq:selector} and \eqref{eq:chain} and the $m+1$ outputs \eqref{eq:output} below, and \cref{lem:realize} records its extra properties.

The diagram has four groups of faults, for the columns, the selectors, the chain and the switch. The radius $r$ enters only through the chain of $L=m+1-r$ faults. Because $L-1$ parity checks link these faults, the specification must pay for the whole chain to flip the marker. The noise model $N_A$ has $n+2m+L+1$ atomic faults. We use binary variables to name a set of these faults. The vector $x\in\F^n$ represents the columns of $H$, and $a,b\in\F^m$ are the two selectors. The vector $u\in\F^L$ represents the chain, and $s\in\F$ is the switch. Each variable is an $X$ fault of weight $1$ on its own edge. The noise model $N_A$ contains all of them, and $N_B$ contains all except $s$. The diagram checks
\begin{align}
a_i+b_i+s&=0\qquad(1\le i\le m), \label{eq:selector}\\
u_j+u_{j+1}&=0\qquad(1\le j<L), \label{eq:chain}
\end{align}
and outputs one marker bit followed by $m$ syndrome bits:
\begin{equation}\label{eq:output}
\ket{s+u_1}\otimes\ket{Hx+b}.
\end{equation}
The selector checks force the switch to come with a fault in exactly one member of every selector pair, so every undetectable fault that uses the switch weighs at least $m+1$. The chain checks force the chain faults to be all present or all absent, so changing the marker without the switch costs $L$.
\Cref{tab:roles} lists what each part of the construction stands for in the covering-radius question.

\begin{table}[t]
\centering
\small
\caption{The parts of the construction and what they stand for in the covering-radius question.}
\label{tab:roles}
\begin{tabularx}{\linewidth}{@{}lX@{}}
\toprule
Part & What it stands for\\
\midrule
column faults $x$ & a choice of columns of $H$, and the specification reaches syndrome $y$ with $\dH(y)$ of them\\
selector pairs $a,b$ & with the switch, they let the new side produce any syndrome $y$ at the same weight $m+1$\\
switch $s$ (only in $N_A$) & the ``for every syndrome'' side of covering radius, one additional atomic fault that, with the selectors, gives every syndrome a switched fault of the same weight $m+1$\\
chain $u$ ($L$ faults) & the radius $r$, through $L=m+1-r$, and it adds $L$ to every marked match of the specification\\
marker output $k$ & tells the switched effects apart from the effects of column faults alone\\
threshold $w=m+2$ & one more than the budget $m+1$, so the switched faults must be matched\\
\bottomrule
\end{tabularx}
\end{table}

\begin{restatable}[realization lemma]{lemma}{realizationlemma}\label{lem:realize}
There is a Clifford ZX state diagram $D$ with $m+1$ outputs, computable in polynomial time from $H$ and $r$, such that for every choice of faults $(x,a,b,u,s)$
\[
D^{(x,a,b,u,s)}=\begin{cases}C_D\,\ket{s+u_1}\otimes\ket{Hx+b}&\text{if \eqref{eq:selector} and \eqref{eq:chain} hold,}\\ 0&\text{otherwise,}\end{cases}
\]
where the scalar $C_D\neq0$ does not depend on the faults. All spiders of $D$ have phase $0$ and degree $1$ or $3$, $D$ has no Hadamard boxes, and the faults sit on distinct internal edges.
\end{restatable}

\begin{figure}[t]
\centering
\includegraphics{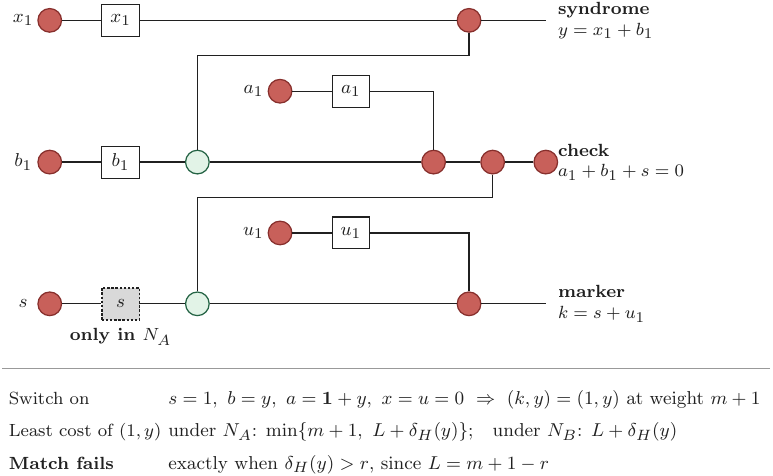}
\caption{The construction for $H=[1]$ and $r=1$, so $L=1$. Boxes mark the edges that carry an atomic fault, and the dashed box is the switch. The rows below give the cheapest way to produce a marked syndrome under each noise model.}
\label{fig:gadget}
\end{figure}

The diagram uses only the four spiders of \cref{sec:prelim}. Every variable gets a preparation spider, and its fault is an $X$ on the outgoing wire, which turns $\sqrt2\ket0$ into $\sqrt2\ket1$. Trees of copy spiders send each bit where it is needed. Syndrome output $i$ is the XOR of $b_i$ and the $x_j$ with $H_{ij}=1$, and the marker output is the XOR of $s$ and $u_1$. Selector check $i$ applies a zero test to $a_i+b_i+s$, and chain check $j$ applies one to $u_j+u_{j+1}$. A failed check makes the map zero, and otherwise every spider contributes a fixed nonzero factor. \Cref{fig:gadget} shows the whole diagram for $H=[1]$ and $L=1$. There $r=1$, so every switched fault is matched. With $r=0$ the chain has two faults and the switched fault for $y=1$ is not. The full proof is in \cref{app:realize}, and the explicit diagrams for $m=1$ are in \cref{app:onerow}.

Because all faults are $X$ faults on distinct edges, two different sets of them never give the same fault. So the weight of a fault is simply the number of variables it sets to one.

\begin{lemma}\label{lem:weights}
Every fault in $\gen{N_A}$ is produced by exactly one set of atomic faults, so $\wt_{N_A}(x,a,b,u,s)=|x|+|a|+|b|+|u|+s$. The same holds for $N_B$ with $s=0$.
\end{lemma}

\begin{proof}
If two sets produced the same fault, their symmetric difference would produce the identity. A nonempty symmetric difference puts an $X$ on at least one edge, so it is empty.
\end{proof}

\subsection{The exact cost of every effect}

An undetectable fault satisfies the checks, so $a=b+s\one_m$ and $u=t\one_L$ for some $t\in\F$. Its effect is the output $(k,y)=(s+t,\,Hx+b)$, and its weight is $|x|+|b+s\one_m|+|b|+Lt+s$. There are only two cases:
\begin{center}
\begin{tabular}{@{}lll@{}}
\toprule
 & weight & effect $(k,y)$\\
\midrule
switch absent, $s=0$ (so $a=b$) & $|x|+2|b|+Lt$ & $(t,\ Hx+b)$\\
switch present, $s=1$ (so $a=b+\one_m$) & $m+1+|x|+Lt$ & $(1+t,\ Hx+b)$\\
\bottomrule
\end{tabular}
\end{center}
The undetectable faults split by whether they use the switch. Those of $N_B$ never do and form the first row, and those of $N_A$ may, so they fill both rows, including faults that mix columns, selectors, the chain and the switch. Both noise models produce the same set of effects, namely every $(k,y)$, and their cheapest weights differ exactly at the marked syndromes with $\dH(y)>r$. With the switch, the choice $x=0$, $b=y$, $a=\one_m+y$, $u=0$ produces the marked effect $(1,y)$ at weight exactly $m+1$, whatever $y$ is. We call it the \emph{switched fault} for $y$.

For an effect $(k,y)$ let $c_A(k,y)$ and $c_B(k,y)$ be its effect costs, as in \cref{lem:effectcost}. The next lemma is the heart of the reduction. It says that under $N_B$ the selectors never beat the columns of $H$, so the cheapest fault with a given effect costs exactly the chain cost plus the minimum coset weight.

\begin{lemma}[exact cost lemma]\label{lem:cost}
For every $k\in\F$ and $y\in\F^m$, $c_B(k,y)=Lk+\dH(y)$.
\end{lemma}

\begin{proof}
By the first row of the table, $c_B(k,y)=Lk+\min\{|x|+2|b|:Hx+b=y\}$. Taking $b=0$ and a cheapest solution of $Hx=y$ gives at most $Lk+\dH(y)$. For the lower bound, let $\iota(b)=(b,0^{n-m})\in\F^n$. The systematic form gives $H\iota(b)=b$, so $Hx+b=y$ implies $H(x+\iota(b))=y$, and hence $\dH(y)\le|x+\iota(b)|\le|x|+|b|\le|x|+2|b|$.
\end{proof}

\begin{corollary}\label{cor:costA}
For every $y\in\F^m$, $c_A(0,y)=\dH(y)$ and $c_A(1,y)=\min\{L+\dH(y),\,m+1\}$.
\end{corollary}

\begin{proof}
Without the switch the costs are those of \cref{lem:cost}. With the switch, the cheapest fault with marker $k$ and syndrome $y$ costs $m+1+L(1-k)$, attained with $x=0$ and $b=y$. For $k=0$ this is never cheaper, since $\dH(y)\le m$ by the systematic columns.
\end{proof}

So the switch caps the cost of every marked syndrome at the same budget $m+1$, while under $N_B$ the marked syndrome $y$ costs $L+\dH(y)$. Since $L+r=m+1$, the specification's cost exceeds the cap exactly when $\dH(y)>r$.

\begin{example}\label{ex:systematic}
The cost formula of \cref{lem:cost} holds even for a syndrome that is reached more cheaply than its weight suggests, and selector faults offer no cheaper match. Take $H=[I_3\mid\one_3]$ and $r=1$, so $L=3$ and $w=5$. The syndrome $111$ has $\dH(111)=1$, through the last column, and $110$ has $\dH(110)=2$. Under $N_B$ the marked effect $(1,111)$ therefore costs $4$, and $(1,110)$ costs $5$. Each switched fault costs $m+1=4$. The switched fault for $111$ is matched by the last column together with the three chain faults, at weight $4$. The switched fault for $110$ has weight $4<5$ and no match, so the check fails, as it should, since $\rho(H)=2>1$. Selector faults do not help $N_B$ either. For instance, $s=0$, $u=0$, $a=b=100$ and $x=0110$ give $Hx+b=111$, the unmarked effect $(0,111)$, at weight $|x|+2|b|=4$, while the last column alone costs $1$. A mixed fault of $N_A$ with both the switch and the full chain has marker $1+1=0$ and weight at least $m+1+L=7$, far above the cost $\dH(y)$ of its unmarked effect.
\end{example}

\subsection{Correctness of the reduction}

The reduction is correct because the switched fault for $y$ is matched exactly when $\dH(y)\le r$, and we now prove \cref{thm:hard} for the $X$ version along these lines. Let $A=(D,N_A)$ and $B=(D,N_B)$.

\emph{The reverse direction always holds.} Every fault of $N_B$ is a fault of $N_A$ on the same diagram, with the same weight by \cref{lem:weights} and the same faulty map. So every fault of $B$ matches itself in $A$, and $B\fb{v}A$ for every $v$, that is, $B\fbu A$.

\emph{Yes-instances.} Assume $\rho(H)\le r$. We show $A\fbu B$, that is, we find a match for every undetectable fault of $A$, whatever its weight. Detectable faults need no match. An undetectable fault without the switch is a fault of $B$ and matches itself. An undetectable fault $F$ with the switch has weight at least $m+1$ by the table. Let $(k,y)$ be its effect. Choose $z$ with $Hz=y$ and $|z|=\dH(y)$, and take in $B$ the fault $x'=z$, $a'=b'=0$, $u'=k\one_L$. It satisfies the checks, produces $(k,y)$, and has weight
\[
|z|+Lk\le\dH(y)+L\le\rho(H)+L\le r+L=m+1\le\wt_{N_A}(F).
\]
This includes the faults with switch and full chain, whose marker contributions cancel. So $A\fbu B$, and with the reverse direction $A\feu B$. The thresholded relations at $w=m+2$ follow.

\emph{No-instances.} Assume $\rho(H)>r$, and choose $y^\star$ with $\dH(y^\star)>r$. The switched fault $F^\star$ for $y^\star$ satisfies all checks, produces $C_D\ket{1}\otimes\ket{y^\star}\neq0$, and has weight $m+1<m+2=w$, so the definition asks for a match. By \cref{lem:cost}, every fault of $B$ that produces this effect has weight at least
\[
c_B(1,y^\star)=L+\dH(y^\star)>L+r=m+1=\wt_{N_A}(F^\star),
\]
and a detectable fault of $B$ gives the zero map, which differs from a nonzero map. So $F^\star$ has no match, and $A\fb{w}B$ fails. Then $A\fbu B$ fails, since it asks for every threshold, and both equivalences fail too.

\emph{All four reductions.} The same instance serves every problem: $(A,B,m+2)$ for the two thresholded relations and $(A,B)$ for the other two. The yes and no cases show that each preserves the answer. The construction takes polynomial time by \cref{lem:realize}, and covering radius is $\PiTwo$-hard~\cite{GMR05,McLoughlin84}. This proves \cref{thm:hard} for $X$ faults. \qed

The no-instance argument also shows that the check first fails at threshold $m+2$. If $\rho(H)>r$, then $A\fb{v}B$ holds exactly for $v\le m+1$. For such $v$, every undetectable fault of $A$ of weight below $v$ lacks the switch and matches itself, and from $m+2$ on the switched fault for $y^\star$ is included.

\subsection{Other Pauli faults}

The $Y$-only variant of \cref{thm:hard} keeps the diagram and its proof, and the $Z$-only variant keeps the proof on the diagram with all colours exchanged. Every fault edge leaves a preparation spider in state $\sqrt2\ket{0}$. Since $Y\ket0=i\ket1$, replacing $X$ by $Y$ multiplies the map of a set of $q$ faults by $i^q$. This factor changes neither detectability nor equality up to a scalar. For $Z$ faults we exchange the colours of all spiders. The four spiders then act in the basis $\ket{+},\ket{-}$ exactly as before, $Z$ maps $\ket{+}$ to $\ket{-}$, and the fault-free map becomes a multiple of $\ket{+}^{\otimes(m+1)}$. The details are in \cref{app:variants}.

%% file: sections/around.tex
\section{Around the classification}\label{sec:around}

Seven results surround the classification, ending with a limit on proof size in the complete rewrite rules. The searches for a cheap logical fault and for a cheap fault with a given effect are $\mathrm{NP}$-complete. The check against the same diagram with its noise model emptied is $\mathrm{coNP}$-complete with a supplied threshold and polynomial without one. When both diagrams are in the linear fragment of our reductions and the new diagram has no checks, directional fault boundedness is $\mathrm{NP}$-complete. The largest passing threshold is $\PiTwo$-hard to compute under one-query Turing reductions, and every fixed threshold is polynomial. Finally, unless $\mathrm{NP}=\mathrm{coNP}$, in any encoding checkable in polynomial time, no polynomial bounds the total encoded size of the shortest derivations in the complete rewrite rules of Rüsch, Kissinger and Rodatz for the yes-instances of our reduction. The proofs are in \cref{app:around}.

\subsection{Two searches with one quantifier}

Two searches are close to the definition. One looks for a cheap undetectable fault that changes the map, and the other for a cheap undetectable fault with a given effect. When the two fault-free maps agree, a counterexample to fault boundedness is a cheap undetectable fault whose effect costs more in the specification than the fault weighs. We first study the two searches on their own. A \emph{logical fault} of $D$ is an undetectable fault $F$ with $D^F\neqs D$, one that survives the checks and changes the map. The problem \emph{cheap logical fault} asks, given $(D,N,w)$, whether $D$ has a logical fault of weight less than $w$. The problem \emph{cheap effect} asks, given $(D,N,w)$ and a set $S_0$ of atomic faults with product $F_0$, whether some undetectable fault $F$ of weight less than $w$ has $D^F\eqs D^{F_0}$.

\begin{restatable}{proposition}{subprop}\label{prop:sub}
Cheap logical fault and cheap effect are $\mathrm{NP}$-complete, and their complements are $\mathrm{coNP}$-complete. Hardness holds for state diagrams with a nonzero fault-free map, unit weights, single-edge $X$ faults on distinct internal edges, phase-free spiders of degree $1$ and $3$, and no Hadamard boxes. For cheap effect it holds with a single output, and also when the target is given as a Pauli on edges or as a Pauli on the output.
\end{restatable}

Membership is a guess of a set of atomic faults followed by the tests of \cref{lem:semantics}. For cheap logical fault we reduce from the $\mathrm{NP}$-complete minimum distance problem for binary codes~\cite{Vardy97}. The diagram copies every fault variable to its own output and checks the parities of $H$. So the logical faults are exactly the nonzero codewords. For cheap effect we reduce from the coset weight problem~\cite{BMvT78}, asking whether $Hx=y$ has a solution with $|x|\le t$. A switch and a repetition chain, as in \cref{sec:hardness}, make sure that the target effect is always produced by some fault of weight exactly $w$, even when $Hx=y$ has no solution. For circuits, cheap logical fault is the decision version of circuit distance. The circuit distance is the least weight of a set of faults that flips no detector and flips a logical observable. Recent work gives exact and heuristic algorithms for computing this distance~\cite{WJH26,CGP26}. On the instances of \cref{thm:hard} a logical fault below the threshold $m+2$ always exists, since the chain alone flips the marker at weight $L\le m+1$.

\subsection{Against the ideal version}

When the specification is the new diagram itself without faults, the second quantifier disappears. The specification can then only reproduce the fault-free map, so a cheap logical fault is a counterexample by itself.

\begin{corollary}\label{cor:ideal}
Given $(D,N,w)$, deciding whether $D$ under $N$ is $w$-fault-bounded by $D$ under the empty noise model is $\mathrm{coNP}$-complete, and so is deciding $w$-fault equivalence of the two.
\end{corollary}

\begin{proof}
Under the empty noise model the only fault is the identity, of weight $0$. So the forward relation holds exactly when every undetectable fault of weight below $w$ produces a map equal to $D$ up to a scalar, that is, when $D$ has no cheap logical fault. The reverse relation always holds~\cite[Prop.~2.15]{RKR25}, because the identity matches the identity, and if $D=0$ the identity is detectable. So both problems are the complement of cheap logical fault, which is $\mathrm{coNP}$-complete by \cref{prop:sub}.
\end{proof}

Without a threshold the comparison with the ideal version becomes easy.

\begin{restatable}{corollary}{idealPcor}\label{cor:idealP}
Given $(D,N)$, deciding whether $D$ under $N$ is fault-bounded by $D$ under the empty noise model is in $\mathrm{P}$, and so is deciding fault equivalence of the two.
\end{restatable}

The sets of atomic faults that produce a nonzero map form the empty set or an affine subspace. When the fault-free map is nonzero, this subspace is linear, and proportionality to the fault-free map is a linear condition on it. Gaussian elimination handles all cases. For example, in \cref{fig:hero} only the empty set and the set of both atomic faults give a nonzero map. These two sets form a linear subspace. But the set of both faults produces $\ket1$, which is not proportional to $\ket0$, so the check fails. The proof, in \cref{app:idealP}, runs the computation of \cref{app:semantics} on two fault sets at once, kept as symbolic parameters. A supplied threshold adds a weight bound to this subspace, and with it the problem is $\mathrm{coNP}$-complete (\cref{cor:ideal}).

So, unless $\mathrm{coNP}=\PiTwo$, the second quantifier comes from the faults of the specification. When the specification is the same diagram with its noise model emptied, the check is $\mathrm{coNP}$-complete with a supplied threshold and polynomial without one. When the specification may have faults of its own, however, the problem is $\PiTwo$-complete, already for pairs in which the new diagram is the specification with one more permitted fault.

\subsection{Linear diagrams without checks on the new side}\label{sec:nochecks}

In the linear fragment, checks on the new diagram can make it insufficient to test faults one variable at a time. Write a diagram built by \cref{lem:linear} as $(E,O,c)$, with checks $E$, outputs $O$ and weights $c$.

\begin{restatable}{proposition}{linearprop}\label{prop:linear}
Let $D_1=(E_1,O_1,c_1)$ and $D_2=(E_2,O_2,c_2)$ be built by \cref{lem:linear} with the same number of outputs and with $v_1$ and $v_2$ variables, and let $E_1$ have no rows. Write $e_j\in\F^{v_1}$ for the $j$-th unit vector. Then $D_1\fb{w}D_2$ holds if and only if for every $j$ with $c_{1,j}<w$ there is a $t^{(j)}\in\F^{v_2}$ with
\[
E_2t^{(j)}=0,\qquad O_2t^{(j)}=O_1e_j,\qquad \textstyle\sum_kc_{2,k}t^{(j)}_k\le c_{1,j}.
\]
For $D_1\fbu D_2$ the same holds with every $j$. Given $(E_i,O_i,c_i)$ and $w$, with weights in binary, both problems are $\mathrm{NP}$-complete, already when $D_1$ has one variable, neither diagram has checks, and every atomic fault of $D_2$ has weight $1$.
\end{restatable}

Matches of single variables add up, in that the sum of their target sets passes every check of the specification, produces the sum of their output vectors, and costs no more than the sum of their weights. The proof is in \cref{app:lin}. On the instances of \cref{thm:hard}, every single variable is detectable or has a match of no greater weight, even on no-instances. This holds because every variable other than the switch belongs to both noise models and can match itself. The selector checks \eqref{eq:selector} make the switch and each selector detectable on its own. But the switch together with one selector from every pair is undetectable. On no-instances, some such combination has no match of no greater weight. So the checks let detectable single faults, which need no matches on their own, combine into an undetectable fault that needs one. Rüsch observed that matches of two undetectable faults combine into a match of their product. So a checker only needs to combine detectable faults. Rüsch used this observation to prune the unit-weight search in his implementation~\cite[Sect.~7.1.1]{Ruesch25}. \Cref{prop:linear} turns this observation into a test of single variables for weighted linear diagrams when the new diagram has no checks, and its hardness part shows that this test is still $\mathrm{NP}$-complete.

\subsection{The largest passing threshold}

The largest passing threshold is $\PiTwo$-hard to compute under one-query Turing reductions, and it can be computed in polynomial time with a $\SigmaTwo$ oracle. Rodatz, Poór and Kissinger characterize the distance of a circuit as the largest threshold at which it is still fault-equivalent to its ideal implementation~\cite[Prop.~3.7]{RPK25}. For general noisy specifications we define
\[
\tau(D_1,D_2)=\sup\{w\ge1: D_1\fb{w}D_2\}\quad\text{and}\quad\tau_\sim(D_1,D_2)=\sup\{w\ge1: D_1\fe{w}D_2\},
\]
with $\sup\emptyset=0$, so the values lie in $\Z_{\ge0}\cup\{+\infty\}$. The set of passing thresholds is closed downwards, because a smaller threshold asks about fewer faults, so $\tau(D_1,D_2)\ge w$ exactly when $D_1\fb{w}D_2$. It is all positive integers as soon as it contains $T_1+1$, where $T_1$ is the total weight of $N_1$. So $\tau=+\infty$ exactly when $D_1\fbu D_2$, and $\tau=0$ exactly when $D_1\neq0$ and $D_1\neqs D_2$. Moreover $\tau_\sim(D_1,D_2)=\min\{\tau(D_1,D_2),\tau(D_2,D_1)\}$.

\begin{restatable}{proposition}{thrprop}\label{prop:thr}
The functions $\tau$ and $\tau_\sim$, with finite values written in binary, are computable in polynomial time with a $\SigmaTwo$ oracle, with at most $\lceil\log_2(T_1+1)\rceil+1$ queries for $\tau$ and at most the sum of the two directional bounds for $\tau_\sim$. Computing either function is $\PiTwo$-hard under polynomial-time Turing reductions that make one query.
\end{restatable}

One query suffices for the lower bound, since the instance of \cref{thm:hard} is a yes-instance exactly when $\tau\ge m+2$, and the upper bound is a binary search over the thresholds up to $T_1+1$, with each query answered by \cref{thm:mem}. Rodatz, Poór and Kissinger state that checking fault equivalence is $\mathrm{NP}$-hard, by reducing the distance of a code to this largest threshold~\cite[Thm.~3.11]{RPK25}. \Cref{prop:thr} places the general function between $\PiTwo$-hardness and $\mathrm{FP}^{\SigmaTwo}$. Their result is also consistent with \cref{cor:ideal}: computing the threshold against an ideal specification can be $\mathrm{NP}$-hard under Turing reductions while checking one supplied threshold is in $\mathrm{coNP}$.

\subsection{Fixed thresholds}

For every fixed threshold, both thresholded relations can be decided in polynomial time.

\begin{restatable}{remark}{parremark}\label{rem:par}
For every fixed $w$, $w$-fault-boundedness and $w$-fault-equivalence can be decided in time $\mathrm{poly}(\ell)\cdot(m_1+1)^{w-1}(m_2+1)^{w-1}$, where $\ell$ is the input length and $m_i$ is the number of atomic faults of $N_i$. So for fixed $w$ both problems are in $\mathrm{P}$. The exponent depends on $w$, so this is a slice-wise polynomial (XP) bound in $w$. It follows that unless $\mathrm{P}=\PiTwo$, neither problem is $\PiTwo$-hard on instances whose threshold is bounded by a constant.
\end{restatable}

The bound holds because every atomic weight is at least $1$, so a set of atomic faults that costs less than $w$ has at most $w-1$ elements, and the same holds for the matching set. \Cref{lem:subsets} then needs only these sets.

\subsection{Proof size for the complete rewrite rules}

The classification limits how short derivations can be in the complete rewrite rules of Rüsch, Kissinger and Rodatz, in which any two fault-equivalent nonzero Clifford diagrams with noise, written with fault gadgets, can be rewritten into each other~\cite[Thm.~6.2]{RKR25}. A derivation in these rules proves fault equivalence. The classification gives the limit directly. If every yes-instance had a short, efficiently checkable proof, a $\PiTwo$-hard problem would be in $\mathrm{NP}$. The point of interest for logic is that it applies to their complete calculus.

\begin{restatable}{corollary}{dercor}\label{cor:der}
Let $I$ be the set of instances produced by the reduction of \cref{thm:hard}, for any one of the four problems.
\begin{enumerate}
\item Unless $\mathrm{NP}=\mathrm{coNP}$, there is no polynomial-time verifier $V$ with a polynomial $p$ such that every yes-instance $x\in I$ has a proof $\pi$ with $|\pi|\le p(|x|)$ and $V(x,\pi)=1$, while $V$ rejects every proof for every no-instance in $I$. The same holds with the yes- and no-instances exchanged.
\item Every yes-instance in $I$ is fault-equivalent, so after the translation of noise into fault gadgets~\cite[Prop.~4.3]{RKR25} it has a derivation in the rules of~\cite[Fig.\,3]{RKR25}. Fix any encoding of derivations such that, given $x\in I$ and a derivation, one can check in polynomial time that it is a valid derivation between the two fault-gadget forms computed from $x$. Unless $\mathrm{NP}=\mathrm{coNP}$, no polynomial bounds the smallest encoded size of these derivations in terms of the instance size.
\end{enumerate}
\end{restatable}

Part~1 follows the reasoning of Cook and Reckhow~\cite{CR79}: such a verifier, composed with the reduction, would decide covering radius in $\mathrm{NP}$. Part~2 is an instance of part~1. The translation adds one fault gadget per atomic fault and has polynomial size. Each rule of~\cite[Fig.\,3]{RKR25} is a local pattern, so we can check each instance in polynomial time. The rules are also sound~\cite[Prop.~3.1]{RKR25}. For the ZXW calculus without noise, Agnew gives a conditional lower bound for the proofs of equality that pass through arithmetic diagrams~\cite[Sect.~6.2.2]{Agnew23}.

%% file: sections/conclusion.tex
\section{Conclusion}\label{sec:conclusion}

In this paper, we asked how hard it is to check the four fault relations of Rüsch, Kissinger and Rodatz, and we proved that all four are $\PiTwo$-complete. Earlier lower bounds compared a diagram with its ideal version, where one cheap undetectable fault that changes the map refutes the check. We instead compared one diagram with itself under two noise models that differ in a single switch fault, and a chain of parity checks left the specification the budget that the covering-radius question allows. Against the same diagram without faults, the check is $\mathrm{coNP}$-complete with a supplied threshold and polynomial without one. Unless $\mathrm{NP}=\mathrm{coNP}$, in any encoding checkable in polynomial time, no polynomial bounds the total encoded size of the shortest derivations in the complete rewrite rules for the yes-instances of our reduction. Builders of rewrite-based compilers for fault-tolerant circuits can check a rewrite against a noisy specification by comparing the minimum costs of nonzero effects on the two sides. This comparison is as hard as covering radius.

%% file: sections/aiuse.tex
\section{Use of generative AI tools}

The authors used ChatGPT and Claude as tools to polish the language of the manuscript and to write the experiment code. All AI-generated content was strictly reviewed by the authors, who take full responsibility for the content of this work.

%% file: appendix/app_membership.tex
\section{Proofs for the membership theorem}\label{app:membership}

This appendix proves \cref{lem:semantics} and gives the size bounds behind \cref{thm:mem}. Let $\ell$ be the input length. Each diagram is given explicitly, as in \cref{sec:prelim}: its generators, their ports, the wires between them and the ordered boundary. Spider phases are integers $k$ standing for $k\pi/2$ and can be reduced modulo $4$. Diagram $D_i$ has $e_i$ edges and $m_i$ atomic faults, each a vector in $\F^{2e_i}$, with weights and threshold in binary. So $e_i$, $m_i$ and the number of generators and ports are $O(\ell)$, and every weight and the threshold have at most $\ell$ bits. Malformed inputs are rejected in polynomial time.

The vectors $s$ and $t$ of \cref{lem:subsets} have instance-dependent lengths $m_1$ and $m_2$. To match the definition of $\PiTwo$ exactly, we give both quantified strings length $2\ell\ge m_1+m_2$. The predicate reads the vectors it needs from disjoint fields at the start of each string and ignores the rest. For equivalence, it reads $m_1$ bits followed by $m_2$ bits. Every vector is represented by some string and every string decodes to a vector, so this padding changes no quantified statement.

\subsection{Proof of the semantics lemma}\label{app:semantics}

\semanticslemma*

\subparagraph*{Closed diagrams as quadratic sums.}
Let $C$ be a closed Clifford diagram, possibly with Pauli faults on its edges. We build in polynomial time integers $h,n\ge0$ and a polynomial
\[
q(x)=c+\sum_{j=1}^na_jx_j+2\sum_{j<k}b_{jk}x_jx_k\pmod 4,\qquad c,a_j\in\Z_4,\ b_{jk}\in\F,
\]
such that the value of $C$ is
\begin{equation}\label{eq:gauss}
\llbracket C\rrbracket=2^{-h/2}\sum_{x\in\F^n}i^{q(x)}.
\end{equation}
We use normalised Hadamards and normalised $X$-basis states; under equality up to a nonzero scalar they are valid representatives. Give each wire a Boolean variable; contracting the network sums over these variables. A Z-spider of phase $k\pi/2$ on wires $z_1,\dots,z_r$ has entry $\sum_{t\in\F}i^{kt}\prod_j[z_j=t]$, so it adds one variable $t$, the linear term $kt$ and $r$ equality constraints. This also covers $r=0$, where the value is $1+i^k$, zero for $k=2$. An X-spider of phase $k\pi/2$ has entry $2^{-r/2}\sum_{t}i^{kt+2t\sum_jz_j}$, because $\langle z|+\rangle=2^{-1/2}$ and $\langle z|-\rangle=2^{-1/2}(-1)^z$; it adds one variable, $r$ to $h$, and the displayed terms. A Hadamard has entries $2^{-1/2}i^{2xy}$. Identities, swaps, cups and caps are products of equality constraints. A fault with bits $(a,b)$ on an edge is represented by $X^aZ^b$, with entry $\langle y|X^aZ^b|x\rangle=[y=x\oplus a]\,i^{2bx}$; for $Y$ this representative differs from the usual matrix by a global phase, which neither test can see.

Every equality constraint has the form $[\lambda(x)=0]$ for an affine form $\lambda$ over $\F$. We remove it with
\[
[\lambda(x)=0]=\tfrac12\sum_{v\in\F}(-1)^{v\lambda(x)},
\]
adding a fresh variable $v$, $2$ to $h$, and $2v\lambda(x)$ to the phase. The result still has the shape of $q$, because $2(z_1\oplus\dots\oplus z_d)\equiv2(z_1+\dots+z_d)\pmod4$ for bits $z_j$, so $2v\lambda(x)$ has only linear terms and quadratic terms with even coefficients. For a network of size $M$ there are $O(M)$ variables and $h=O(M)$, $q$ takes $O(M^2)$ bits, and no large tensor is ever written down.

\subparagraph*{The squared magnitude.}
Let $S=\sum_xi^{q(x)}$, let $f(x)=q(x)-q(0)$, and let $B\in\F^{n\times n}$ be the symmetric matrix with $B_{jj}=a_j\bmod2$ and $B_{jk}=B_{kj}=b_{jk}$. For a linear term, $x_j\oplus u_j=x_j+u_j-2x_ju_j$; for a quadratic term with even coefficient the product can be taken modulo $2$. Hence
\begin{equation}\label{eq:polar}
f(x\oplus u)-f(x)-f(u)\equiv2x^{\mathsf T}Bu\pmod4.
\end{equation}
Substituting $y=x\oplus u$,
\[
|S|^2=\sum_{x,y}i^{q(y)-q(x)}=\sum_ui^{f(u)}\sum_x(-1)^{x^{\mathsf T}Bu}=2^n\sum_{u\in K}i^{f(u)},
\]
where $K=\ker B$ has dimension $d$; the inner sum vanishes when $Bu\ne0$, because the terms for $x$ and $x\oplus e_j$ cancel when $(Bu)_j=1$. By \eqref{eq:polar}, $f$ is additive on $K$, and $2f(u)=f(u\oplus u)=0$, so $f$ takes values in $\{0,2\}$ on $K$. If $f$ vanishes on $K$, the sum is $2^d$; otherwise translation by a $v$ with $f(v)=2$ pairs each term with its negative. So
\[
|\llbracket C\rrbracket|^2=\begin{cases}2^{n+d-h}&\text{if $f$ vanishes on $K$,}\\0&\text{otherwise.}\end{cases}
\]
A basis of $K$ comes from Gaussian elimination, and $f$ vanishes on $K$ exactly when it vanishes on the basis. This takes $O(n^3)$ operations, and the exponent $n+d-h$ has $O(\log M)$ bits. The calculation is exact, including when cancellation makes the value zero. The same zero-or-power-of-two formula for such sums is a theorem of Guan and Regan~\cite[Thm.~4.4]{GR19}, and we include the short derivation because the proof of \cref{cor:idealP} reuses it with symbolic faults.

\subparagraph*{Zero test.}
For an open diagram $A$, let $a$ be the vector of its matrix entries. Join a copy of $A$ with all phases negated, which represents the entrywise complex conjugate, to $A$ along every corresponding boundary wire. The closed diagram $C_{AA}$ has value $\sum_\alpha\overline{a_\alpha}a_\alpha=\|a\|^2$ and size $O(M)$. Hence $A=0$ exactly when $|\llbracket C_{AA}\rrbracket|^2=0$, which the previous step decides. No unitarity or nonzero post-selection probability is assumed.

\subparagraph*{Equality up to a nonzero scalar.}
Build $C_{AA}$, $C_{BB}$ and $C_{AB}$, with values $\langle a,a\rangle$, $\langle b,b\rangle$ and $\langle a,b\rangle$, and compute $U=|C_{AA}|^2$, $V=|C_{BB}|^2$ and $W=|C_{AB}|^2$. If $U=V=0$, both maps are zero and count as equal. If exactly one of $U,V$ is zero, they differ. Otherwise both are nonzero, and with $\lambda=\langle a,b\rangle/\langle a,a\rangle$,
\[
\|b-\lambda a\|^2=\langle b,b\rangle-\frac{|\langle a,b\rangle|^2}{\langle a,a\rangle},
\]
so $b=\lambda a$ exactly when $|\langle a,b\rangle|^2=\langle a,a\rangle\langle b,b\rangle$, that is, when $W^2=UV$; then $\lambda\ne0$ because $b\ne0$. All three numbers are $0$ or powers of two $2^{e}$ with signed integer exponents $e$ of $O(\log M)$ bits, so after the zero cases the test compares $2e_W$ with $e_U+e_V$ exactly. Faults are inserted as at most one Pauli per edge after their products are computed. This proves \cref{lem:semantics}. \qed

\subsection{Size bounds}

Computing $P_i(s)$ takes $O((m_i+1)(e_i+1))$ bit operations: start from the zero vector and add the selected atomic faults. Each weight is below $2^\ell$, so $0\le C_i(s)\le m_i(2^\ell-1)$ has $O(\ell)$ bits and is computed with $O(m_i\ell)$ bit operations; comparisons take $O(\ell)$. The total weights $T_i$ and the threshold $W=1+\max\{T_1,T_2\}$ have $O(\ell)$ bits as well, and $W\ge1$ even for empty noise models.

\subsection{Equivalence and the relations without threshold}

\subparagraph*{Equivalence.} If $D_1\fe{w}D_2$, choose $t_2$ for $s_1$ and $t_1$ for $s_2$ independently by \cref{lem:subsets}. Conversely, if the combined predicate holds, fixing $s_2=0$ and letting $s_1$ vary gives $D_1\fb{w}D_2$ by \cref{lem:subsets}, and fixing $s_1=0$ gives $D_2\fb{w}D_1$.

\subparagraph*{One threshold suffices.} Every fault of $D_i$ is $P_i(s)$ for some $s$, so its weight is at most $C_i(s)\le T_i<W$. Hence $D_1\fb{W}D_2$ already checks every fault of $D_1$, and the condition for a single fault does not depend on the threshold, so it implies $D_1\fb{w}D_2$ for every $w$. The converse is part of the definition of $D_1\fbu D_2$. The same $W$ works in both directions, which gives the claim for $\feu$. Equivalently, at $W$ the first disjunct of $R_{12,W}$ is always false, and fault boundedness without threshold is the predicate
\[
\forall s\ \exists t:\quad D_1^{P_1(s)}=0\ \lor\ \bigl(C_2(t)\le C_1(s)\land D_1^{P_1(s)}\eqs D_2^{P_2(t)}\bigr).
\]

%% file: appendix/app_hardness.tex
\section{Proofs for the hardness theorem}\label{app:hardness}

\subsection{Proof of the realization lemma}\label{app:realize}

\realizationlemma*

We use the four spiders of \cref{sec:prelim}. A preparation $X_{0,1}=\ket{+}+\ket{-}=\sqrt2\ket0$ becomes $\sqrt2\ket1$ when an $X$ sits on its outgoing wire, so a preparation with a fault edge realizes a bit $v$ as $\sqrt2\ket v$. A copy spider satisfies $Z_{1,2}\ket v=\ket{v,v}$, and a tree of copy spiders makes any positive number of copies. An XOR spider $X_{2,1}=\ket{+}\bra{++}+\ket{-}\bra{--}$ satisfies
\[
X_{2,1}\ket{p,q}=\tfrac12\bigl(\ket++(-1)^{p+q}\ket-\bigr)=\tfrac1{\sqrt2}\ket{p+q},
\]
and a tree of them computes the XOR of its inputs up to a nonzero factor that does not depend on the bits. A zero test $X_{1,0}=\bra++\bra-=\sqrt2\bra0$ gives $\sqrt2$ on $\ket0$ and $0$ on $\ket1$.

\subparagraph*{Construction.} Create one preparation for each of $x_j$, $a_i$, $b_i$, $u_j$ and $s$, and let its outgoing wire be the fault edge of that variable. $N_A$ puts an $X$ of weight $1$ on every fault edge, and $N_B$ omits the one of $s$. Copy trees send each prepared bit to the following places:
\begin{center}
\begin{tabular}{@{}ll@{}}
\toprule
bit & destinations\\
\midrule
$x_j$ & syndrome output $i$ for each $i$ with $H_{ij}=1$\\
$a_i$ & selector check $i$\\
$b_i$ & selector check $i$ and syndrome output $i$\\
$s$ & all $m$ selector checks and the marker output\\
$u_1$ & marker output, and chain check $1$ if $L>1$\\
$u_j$, $1<j<L$ & chain checks $j-1$ and $j$\\
$u_L$, $L>1$ & chain check $L-1$\\
\bottomrule
\end{tabular}
\end{center}
Every variable has at least one destination, because zero columns were deleted, and a variable with one destination needs no copy spider. Syndrome output $i$ is the XOR of $b_i$ and the $x_j$ with $H_{ij}=1$. The marker output is the XOR of $s$ and $u_1$. Selector check $i$ computes $(a_i+b_i)+s$ with two XOR spiders and ends in a zero test. Chain check $j$ computes $u_j+u_{j+1}$ with one XOR spider and ends in a zero test. Wires are ordinary, and permutations use swaps. Each fault edge joins a preparation to a copy or XOR spider, so it is internal, and the fault edges are distinct because they leave different preparations.

\subparagraph*{Evaluation.} For any choice of faults the preparations give a product of basis states carrying the chosen bits. The copy trees keep basis values, the XOR trees compute the stated linear functions, and each zero test kills exactly the choices that violate its check. If no check fails, the output is the basis state $\ket{s+u_1}\otimes\ket{Hx+b}$ times the product of the spider factors. Each factor is the same nonzero number whenever its computation is nonzero, so the product $C_D$ is nonzero and independent of the faults.

\subparagraph*{Size.} Let $h$ be the number of nonzero entries of $H$. There are $n+2m+L+1$ preparations, $h+2m+L$ XOR spiders, $m+L-1$ zero tests, and $O(h+n+m+L)$ copy spiders. Since $L\le m+1$, the diagram has polynomial size, even with all permutations written as swaps. Every spider has phase $0$ and degree $1$ or $3$, and there are no Hadamard boxes. \qed

Two consequences are used in \cref{sec:hardness}. The fault-free choice satisfies all checks, so $D=C_D\ket{0}^{\otimes(m+1)}\neq0$. Two undetectable faults give equal maps up to a nonzero scalar exactly when their marker and syndrome outputs agree, because distinct basis states are linearly independent.

\subsection{The diagrams for one row}\label{app:onerow}

After normalisation every one-row instance becomes $H=[1]$, with $r=0$ (a no-instance, $L=2$) or $r=1$ (a yes-instance, $L=1$), and $w=3$ in both cases. Write $\mathsf{P}_v$, $\mathsf{C}_v$, $\mathsf{Q}_v$ and $\mathsf{T}_v$ for a preparation, copy, XOR and zero test, and mark fault edges with $*$.

For $L=1$ the diagram has the preparations $\mathsf{P}_x,\mathsf{P}_a,\mathsf{P}_b,\mathsf{P}_s,\mathsf{P}_{u_1}$ and the copies $\mathsf{C}_b,\mathsf{C}_s$. It also has the XORs $\mathsf{Q}_y,\mathsf{Q}_k,\mathsf{Q}_c,\mathsf{Q}_d$ and the zero test $\mathsf{T}_c$. The edges from the preparations are $\mathsf{P}_x\to \mathsf{Q}_y$ $(*)$, $\mathsf{P}_a\to \mathsf{Q}_c$ $(*)$, $\mathsf{P}_b\to \mathsf{C}_b$ $(*)$, $\mathsf{P}_s\to \mathsf{C}_s$ $(*)$ and $\mathsf{P}_{u_1}\to \mathsf{Q}_k$ $(*)$. The edges from the copies are $\mathsf{C}_b\to \mathsf{Q}_y$, $\mathsf{C}_b\to \mathsf{Q}_c$, $\mathsf{C}_s\to \mathsf{Q}_k$ and $\mathsf{C}_s\to \mathsf{Q}_d$. The remaining edges are $\mathsf{Q}_c\to \mathsf{Q}_d$, $\mathsf{Q}_d\to \mathsf{T}_c$ and the edges from $\mathsf{Q}_k$ and $\mathsf{Q}_y$ to the marker and syndrome outputs. So $\mathsf{Q}_y=x+b$, $\mathsf{Q}_k=s+u_1$, $\mathsf{Q}_c=a+b$ and $\mathsf{Q}_d=a+b+s$, and
\[
D^{(x,a,b,u_1,s)}=\begin{cases}2\ket{s+u_1,\,x+b}&\text{if }a+b+s=0,\\0&\text{otherwise.}\end{cases}
\]
The scalar $2$ comes from five preparations, four XOR spiders and one zero test. This is the diagram of \cref{fig:gadget}.

For $L=2$, add $\mathsf{P}_{u_2}$, $\mathsf{C}_{u_1}$, $\mathsf{Q}_u$ and $\mathsf{T}_u$, and replace the edge $\mathsf{P}_{u_1}\to \mathsf{Q}_k$ by $\mathsf{P}_{u_1}\to \mathsf{C}_{u_1}$ $(*)$, $\mathsf{C}_{u_1}\to \mathsf{Q}_k$, $\mathsf{C}_{u_1}\to \mathsf{Q}_u$, $\mathsf{P}_{u_2}\to \mathsf{Q}_u$ $(*)$ and $\mathsf{Q}_u\to \mathsf{T}_u$. The new check is $u_1+u_2=0$, and the map is $2\sqrt2\ket{s+u_1,\,x+b}$ when $a+b+s=0$ and $u_1=u_2$, and $0$ otherwise.

The following table gives the map of every set of faults. For $L=2$ and $u_1\ne u_2$ the map is zero. Otherwise let $t=u_1$, write $\bar t=1+t$, and multiply every entry by $2$ (for $L=1$) or $2\sqrt2$ (for $L=2$). $N_A$ uses all rows and $N_B$ the first four.
\begin{center}
\begin{tabular}{@{}ccccc@{}}
\toprule
$s$ & $a$ & $b$ & $x=0$ & $x=1$\\
\midrule
0&0&0&$\ket{t,0}$&$\ket{t,1}$\\
0&0&1&$0$&$0$\\
0&1&0&$0$&$0$\\
0&1&1&$\ket{t,1}$&$\ket{t,0}$\\
1&0&0&$0$&$0$\\
1&0&1&$\ket{\bar t,1}$&$\ket{\bar t,0}$\\
1&1&0&$\ket{\bar t,0}$&$\ket{\bar t,1}$\\
1&1&1&$0$&$0$\\
\bottomrule
\end{tabular}
\end{center}
The fault given by a row, a column and a chain choice has weight $x+a+b+s+u_1+\dots+u_L$. For $r=0$, the switch with the $b$ fault produces $\ket{1,1}$ at weight $2<3$. Under $N_B$ the cheapest fault with this output is the column fault with both chain faults, of weight $c_B(1,1)=2+1=3$, as \cref{lem:cost} says; the choice $a=b=1$, $u_1=u_2=1$ also produces it, at weight $4$. So the switched fault has no match, as it should for a no-instance. For $r=1$, the cheapest weights under $N_B$ are $0,1,1,2$ for the outputs $(0,0),(0,1),(1,0),(1,1)$; for $(1,1)$ the cheapest fault is the column fault with the chain fault. Every undetectable fault of $N_A$ with the switch has weight at least $2$, so each has a match, and every fault without the switch matches itself.

\subsection{Other Pauli faults}\label{app:variants}

\subparagraph*{$Y$ faults.} Keep the diagram and put a $Y$ on every fault edge where the $X$ version has an $X$. Every fault edge leaves a preparation in state $\sqrt2\ket0$, and $Y\ket0=i\ket1$, so a set of $q$ such faults gives $i^q$ times the map of the corresponding $X$ faults. Detectability and equality up to a nonzero scalar are unchanged, and \cref{lem:weights} holds as before because the faults act on distinct edges.

\subparagraph*{$Z$ faults.} Exchange the colours of all spiders and use $Z$ faults. In the basis $\ket{\tilde0}=\ket+$, $\ket{\tilde1}=\ket-$ the exchanged spiders satisfy $Z_{0,1}=\sqrt2\ket{\tilde0}$, $X_{1,2}\ket{\tilde v}=\ket{\tilde v,\tilde v}$, $Z_{2,1}\ket{\tilde p,\tilde q}=\tfrac1{\sqrt2}\ket{\widetilde{p+q}}$ and $Z_{1,0}=\sqrt2\bra{\tilde0}$, and $Z\ket{\tilde0}=\ket{\tilde1}$. So the realization lemma holds in this basis, distinct output strings still give orthogonal states, and the fault-free map is $C_D\ket{+}^{\otimes(m+1)}\neq0$. All other properties of \cref{thm:hard} are kept: one diagram for both noise models, unit weights, noise models that differ in one atomic fault, phase-free spiders of degree $1$ and $3$, and no Hadamard boxes. In both variants the correctness argument of \cref{sec:hardness} goes through word for word.

%% file: appendix/app_around.tex
\section{Proofs for the results around the classification}\label{app:around}

\subsection{The one-quantifier pieces}\label{app:sub}

\subprop*

\subparagraph*{Membership in NP.} For both problems a certificate is a set $S$ of atomic faults. The verifier computes the fault $F_S$ and the cost $\omega(S)=\sum_{A\in S}N(A)$, rejects unless $\omega(S)<w$, and then tests with \cref{lem:semantics} that $D^{F_S}\neq0$ and $D^{F_S}\neqs D$ (cheap logical fault), or that $D^{F_S}\ne0$ and $D^{F_S}\eqs D^{F_0}$ (cheap effect). An accepted set gives a fault of weight at most $\omega(S)<w$ with the required property. Conversely, a fault with the property has a cheapest set $S$ with $\omega(S)=\wt_N(F)<w$, which passes. No minimum weight is computed.

\linearlemma*

\subparagraph*{Proof of \cref{lem:linear}.} The construction is that of \cref{app:realize}: one preparation per variable with its fault on the outgoing wire, copy trees to the rows of $E$ and $O$ where the variable occurs plus one extra copy ending in $Z_{1,0}$, which maps every basis state to $1$ and keeps every fault edge internal; an XOR tree and a zero test per row of $E$; an XOR tree and an output per row of $O$; a singleton XOR is a wire and an empty one a fault-free preparation. With $h$ ones in $E$ and $O$, the diagram has $O(h+v+p+q)$ spiders before routing, and explicit swaps add at most a quadratic factor, so it has polynomial size; the binary weights are copied to the atoms. The weights are exact because the faults sit on distinct edges, as in \cref{lem:weights}: each fault is produced by exactly one set, so its weight is $\sum_jc_ju_j$. The diagram uses phase-free spiders of degree $1$ and $3$ only, has no inputs, and its fault-free map is $\lambda\ket{0^q}\neq0$.

\subparagraph*{Cheap logical fault is NP-hard.} The minimum distance problem asks, given $H\in\F^{r\times n}$ and $t>0$, whether some $x$ has $Hx=0$ and $1\le|x|\le t$; it is $\mathrm{NP}$-complete under many-one reductions~\cite{Vardy97}, see also~\cite[Sect.~1.1]{GJS25} and~\cite[Sect.~II.C]{KK23}. Apply \cref{lem:linear} with unit weights, $E=H$, $O=I_n$ and $w=t+1$. Then $D^{F_x}=\lambda\ket x$ when $Hx=0$ and $0$ otherwise, and $D=\lambda\ket{0}$. For an undetectable fault, $D^{F_x}\eqs D$ holds exactly when $x=0$, since distinct basis states are not proportional; exposing every variable is what makes this true. So a logical fault of weight below $t+1$ is exactly a nonzero codeword of weight at most $t$.

\subparagraph*{Cheap effect is NP-hard.} The coset weight problem asks, given $H\in\F^{r\times n}$, $y\in\F^r$ and $t\ge0$, whether some $x$ has $Hx=y$ and $|x|\le t$~\cite{BMvT78}. Let $T=\min\{t,n\}$, $k=T+1$ and $w=T+2$. Use the variables $(x,b,z_1,\dots,z_k)$, all unit-weight $X$ faults, the checks
\[
Hx+(b\oplus z_1)\,y=0\qquad\text{and}\qquad z_i\oplus z_{i+1}=0\quad(1\le i<k),
\]
and the single output $b$. \Cref{lem:linear} gives $D^{F_{x,b,z}}=\lambda\ket b$ when $Hx=(b\oplus z_1)y$ and $z$ is constant, and $0$ otherwise, with weight $|x|+b+|z|$. The target is the set $u_0=(0,1,1^k)$, which satisfies all checks, produces $\lambda\ket1$ and has weight $1+k=w$; so the target is always reachable and nontrivial, even when $Hx=y$ has no solution. If $Hx=y$ with $|x|\le T$, the fault $(x,1,0^k)$ produces $\lambda\ket1$ at weight $|x|+1<w$. Conversely, a fault of weight below $w$ producing $\lambda\ket1$ has $b=1$ and constant $z$; $z=1^k$ would cost at least $1+k=w$, so $z=0^k$, and then $Hx=y$ with $|x|+1<T+2$, so $|x|\le T\le t$. In fact the cheapest fault with the target effect costs $\min\{1+\dH(y),\,w\}$. The same instance works when the target is given as the Pauli on the fault edges selected by $u_0$, or as the Pauli $X$ on the single output, since $XD=\lambda\ket1=D^{F_{u_0}}$.

\subparagraph*{Complements.} For an $\mathrm{NP}$-complete language, its complement is $\mathrm{coNP}$-complete under the same reductions, and the reductions above produce instances with the stated restrictions whatever the answer.

\subsection{The ideal version without a threshold}\label{app:idealP}

\idealPcor*

Let $A_1,\dots,A_m$ be the atomic faults of $N$, let $P(s)=\prod_{j:s_j=1}A_j$ for $s\in\F^m$, let $D_s=D^{P(s)}$, and let $a_s$ be the vector of matrix entries of $D_s$. Every fault $F\in\gen{N}$ is some $P(s)$ and has finite weight. So the threshold $w=\wt_N(F)+1$ includes $F$. Taking all thresholds therefore gives
\begin{equation}\label{eq:idealP}
D\text{ under }N\fbu D\text{ under }\emptyset\iff\text{for every }s\in\F^m:\ D_s=0\ \text{or}\ D_s\eqs D_0.
\end{equation}
The reverse relation always holds, as in the proof of \cref{cor:ideal}, so both problems ask \eqref{eq:idealP}.

\subparagraph*{Inner products for all fault sets at once.} Let $p=(s,t)\in\F^{2m}$. Take two copies of $D$ and insert exactly one Pauli box $X^{\alpha}Z^{\beta}$ on each edge of each copy. Use the linear forms for $P(s)$ to set the bits in the first copy and those for $P(t)$ to set the bits in the second. Keep the box even when it is the identity. Negate all spider phases in the first copy and join the copies along corresponding boundary wires, as in the zero test of \cref{app:semantics}. The closed diagram has value $\langle a_s,a_t\rangle$; the representatives $X^\alpha Z^\beta$ are real, and a different representative changes $a_s$ only by a global phase, which affects neither the vanishing nor the absolute value of an inner product. Run the construction of \cref{app:semantics} with $p$ as parameters. A Pauli box has entry $[y=x\oplus\alpha(p)]\,i^{2\beta(p)x}$, and removing its constraint adds $2v(y+x+\alpha(p))$. So $p$ enters only through terms $2\cdot(\text{bit of }p)\cdot(\text{summation variable})$, while the variables, $h$ and $q$ do not depend on $p$:
\[
\langle a_s,a_t\rangle=2^{-h/2}\sum_{x\in\F^n}i^{q(x)+2x^{\mathsf T}Mp}
\]
for a binary matrix $M$. The added term is linear in $x$ with even coefficients, so it leaves the matrix $B$ of \eqref{eq:polar} and its kernel $K$ unchanged. Let $f(x)=q(x)-q(0)$ and $d=\dim K$. Computing the squared magnitude then gives
\[
|\langle a_s,a_t\rangle|^2=\begin{cases}\gamma=2^{n+d-h}&\text{if }u_j^{\mathsf T}Mp=f(u_j)/2\text{ for }1\le j\le d,\\0&\text{otherwise,}\end{cases}
\]
where $u_1,\dots,u_d$ is a basis of $K$ and $f(u_j)/2\in\{0,1\}$ is read as an element of $\F$. This is an affine system $Ls+Rt=c$, computable in polynomial time, and $\gamma>0$ is the same for all $s,t$.

\subparagraph*{Consequences.} With $t=s$ the inner product is $\|a_s\|^2$, so $U=\{s:D_s\ne0\}=\{s:(L+R)s=c\}$ is empty or an affine subspace. For $s,t\in U$ we have $\|a_s\|^4=\|a_t\|^4=\gamma$, so $|\langle a_s,a_t\rangle|^2\le\|a_s\|^2\|a_t\|^2=\gamma$, with equality exactly when $a_s$ and $a_t$ are proportional. Hence, for $s,t\in U$, $D_s\eqs D_t$ holds exactly when $Ls+Rt=c$, that is, when $L(s+t)=0$, since $(L+R)t=c$. The scalars of proportionality may depend on $s$; only the condition is linear.

\subparagraph*{The algorithm.} Solve $(L+R)s=c$ by Gaussian elimination. If it has no solution, every faulty map is zero and \eqref{eq:idealP} holds. If it has a solution but $c\ne0$, then $0\notin U$, so $D=D_0=0$ while some $D_s\ne0$, and \eqref{eq:idealP} fails. If $c=0$, then $U=\ker(L+R)$ contains $0$, and \eqref{eq:idealP} holds exactly when $\ker(L+R)\subseteq\ker L$, which is checked on a basis. All matrices have polynomial size. The weights are never used, and correlated or dependent atoms need no care, since the argument works on all of $\F^m$. This proves \cref{cor:idealP}. \qed

\subsection{Without checks on the new diagram}\label{app:lin}

\linearprop*

Write $\omega_i(u)=\sum_kc_{i,k}u_k$. By \cref{lem:linear}, a set $u$ of $D_i$ gives $\lambda_i\ket{O_iu}$ when $E_iu=0$ and $0$ otherwise, at weight $\omega_i(u)$, and distinct basis states are not proportional. Since $E_1$ has no rows, every set of $D_1$ gives a nonzero map, and by \cref{lem:subsets} $D_1\fb{w}D_2$ holds exactly when every $s$ with $\omega_1(s)<w$ has a $t$ with $E_2t=0$, $O_2t=O_1s$ and $\omega_2(t)\le\omega_1(s)$. Taking $s=e_j$ gives the condition of \cref{prop:linear}. Conversely, if $s_j=1$ then $c_{1,j}\le\omega_1(s)<w$, so $t^{(j)}$ exists. The sum $t=\sum_{j:s_j=1}t^{(j)}$ over $\F$ has $E_2t=0$ and $O_2t=O_1s$ by linearity, and $\omega_2(t)\le\sum_{j:s_j=1}\omega_2(t^{(j)})\le\sum_{j:s_j=1}c_{1,j}=\omega_1(s)$, because adding over $\F$ can only cancel variables; the empty $s$ is matched by $t=0$. For $D_1\fbu D_2$ take $w=1+\sum_jc_{1,j}$. Membership in $\mathrm{NP}$: guess the vectors $t^{(j)}$ and check them. For hardness take a coset weight instance $(H,y,t_0)$ with $n$ columns~\cite{BMvT78} and put $T=\min\{t_0,n\}$. Let neither diagram have checks, let $D_1$ have one variable with output $O_1=(y;1)$ and weight $T+1$, let $D_2$ have outputs $O_2=\mathrm{diag}(H,1)$ and unit weights, and let $w=T+2$. A match for the variable of $D_1$ is exactly a vector $(x,1)$ with $Hx=y$ and $|x|+1\le T+1$, that is, $|x|\le t_0$. The same instance works without a threshold. \qed

\subsection{The largest passing threshold}\label{app:thr}

\thrprop*

\subparagraph*{Monotonicity and saturation.} The condition of \cref{def:relations} on a single fault does not mention $w$, so $D_1\fb{w}D_2$ implies $D_1\fb{w'}D_2$ for $1\le w'\le w$. Every fault of $D_1$ has weight at most $T_1$, so for $w\ge T_1+1$ the relation $D_1\fb{w}D_2$ checks all faults and does not depend on $w$; hence $D_1\fbu D_2$ holds exactly when $D_1\fb{T_1+1}D_2$. So the set of passing thresholds is empty, $\{1,\dots,\tau\}$ with $1\le\tau\le T_1$, or all positive integers. Only the identity has weight $0$, so $D_1\fb{1}D_2$ says that $D_1=0$ or $D_2\eqs D_1$, which gives the characterisation of $\tau=0$. The thresholds passing for $\fe{w}$ are the intersection of the two directional sets, so $\tau_\sim$ is the minimum of the two directional values.

\subparagraph*{Upper bound.} By \cref{thm:mem}, the complement of $w$-fault-boundedness is in $\SigmaTwo$, so one oracle query answers whether $D_1\fb{w}D_2$. Compute $T_1$ and ask about $T_1+1$; if the answer is yes, output $+\infty$. Otherwise binary search on $[0,T_1+1]$ with the invariant that $lo=0$ or $D_1\fb{lo}D_2$, and that $D_1\nfb{hi}D_2$; this takes at most $\lceil\log_2(T_1+1)\rceil$ further queries, each of size $O(\ell)$. For $\tau_\sim$, compute both directional values and take the minimum.

\subparagraph*{Lower bound.} For the instances $(D,N_A,D,N_B,m+2)$ of \cref{thm:hard}, with $A=(D,N_A)$ and $B=(D,N_B)$, monotonicity gives $A\fb{m+2}B$ exactly when $\tau(A,B)\ge m+2$, and likewise $A\fe{m+2}B$ exactly when $\tau_\sim(A,B)\ge m+2$. So covering radius is decided by one call to $\tau$, or to $\tau_\sim$, and one comparison, and covering radius is $\PiTwo$-complete~\cite{GMR05}. On these instances $\tau$ takes only two values: $m+1$ on no-instances, by the first-failure statement of \cref{sec:hardness}, and $+\infty$ on yes-instances.

\parremark*

\subparagraph*{Fixed thresholds.} By \cref{lem:subsets}, $D_1\fb{w}D_2$ holds exactly when each $s$ with $C_1(s)\le w-1$ has $D_1^{P_1(s)}=0$ or a $t$ with $C_2(t)\le C_1(s)$ and $D_1^{P_1(s)}\eqs D_2^{P_2(t)}$. Weights are at least $1$, so such $s$ and $t$ have at most $w-1$ ones: at most $(m_1+1)^{w-1}$ choices of $s$ and $(m_2+1)^{w-1}$ of $t$. Each test takes polynomial time by \cref{lem:semantics}, which proves \cref{rem:par}; for $w$-fault-equivalence run both directions.

\subsection{Proof size}\label{app:der}

\dercor*

Let $f$ be the reduction of \cref{thm:hard} for one of the four problems and $I$ its image.

\subparagraph*{Part 1.} Suppose $V$ and $p$ exist. Then covering radius is in $\mathrm{NP}$: on input $x$, guess $\pi$ with $|\pi|\le p(|f(x)|)$ and run $V(f(x),\pi)$. This accepts exactly the yes-instances, because $V$ is complete and sound on $I$. Covering radius is $\PiTwo$-complete~\cite{GMR05,McLoughlin84}, so $\PiTwo\subseteq\mathrm{NP}$, hence $\mathrm{coNP}\subseteq\PiTwo\subseteq\mathrm{NP}$ and $\mathrm{NP}=\mathrm{coNP}$. With the yes- and no-instances exchanged, the same guess decides the complement of covering radius in $\mathrm{NP}$, so covering radius is in $\mathrm{coNP}$; then $\PiTwo\subseteq\mathrm{coNP}$, hence $\mathrm{NP}\subseteq\PiTwo\subseteq\mathrm{coNP}$ and again $\mathrm{NP}=\mathrm{coNP}$.

\subparagraph*{Part 2.} On $I$ the reverse direction always holds, and each of the four relations at a yes-instance implies $A\fb{m+2}B$, which by the no case of \cref{sec:hardness} happens only for yes-instances of covering radius, where the yes case gives $A\fbu B$. So every yes-instance satisfies $A\feu B$. Both sides are the same nonzero Clifford diagram. The nonzero assumptions of the results used to prove the completeness theorem~\cite[Thm.~6.2]{RKR25} therefore hold. So the theorem gives a derivation in the rules of~\cite[Fig.\,3]{RKR25} between the fault-gadget forms of the two noisy diagrams~\cite[Prop.~4.3]{RKR25}. The fault-gadget form adds one gadget per atomic fault, so it has polynomial size. Conversely, the rules are sound for fault equivalence~\cite[Prop.~3.1]{RKR25}, and fault equivalence is compositional and transitive, so any derivation between the two fault-gadget forms certifies $A\feu B$ and hence each of the four relations. Encode a derivation as a list of its intermediate diagrams. For each step, record the rule with its direction and parameters. Also record how the rule matches the diagram and how to identify the untouched context. The verifier compares the first and last entries of the list with the two fault-gadget forms computed from $x$. The rules of~\cite[Fig.\,3]{RKR25} fall into three groups. The first is the six fault-free Clifford axioms (fusion, copy, colour change, identity elimination, bialgebra, $\pi$-copy). Three rules move fault gadgets ($\mathrm{Elim}_{\mathrm{fe}}$, $\mathrm{XPhase}_{\mathrm{fe}}$, $\mathrm{Commute}_{\mathrm{fe}}$). Four rules change atomic faults. One is $\mathrm{Scalar}_{\mathrm{fe}}$. The rule $\mathrm{Merge}_{\mathrm{fe}}$ keeps $\min(w_1,w_2)$. The rule $\mathrm{Comb}_{\mathrm{fe}}$ adds a gadget of weight $w_1+w_2$. The fourth rule, $\mathrm{Detect}_{\mathrm{fe}}$, has $n$ legs and weights $w_1+w_i$. Each is a graph pattern with a variable number of legs and labelled spiders, and none has a semantic side condition. To check a step, the verifier tests whether the listed match embeds the pattern into the diagram. It also checks the labels against the rule's arithmetic, using phases modulo $4$ and sums and minima of binary numbers for weights. Using the listed identification, it checks that the next diagram is the same context with the pattern replaced. So validity is checkable in polynomial time. If a polynomial bounded the smallest encoded derivation for every yes-instance in $I$, guessing and checking such a derivation would give a verifier as in part~1, so $\mathrm{NP}=\mathrm{coNP}$. The same conclusion holds for any encoding for which, given $x$ and a derivation, one can check in polynomial time that it is a valid derivation between the two fault-gadget forms computed from $x$.